\documentclass{article}

\usepackage{microtype}
\usepackage{graphicx}
\usepackage{subcaption}
\usepackage{booktabs}
\usepackage{hyperref}

\usepackage[preprint]{icml2027}

\usepackage{amsmath}
\usepackage{amssymb}
\usepackage{mathtools}
\usepackage{dsfont}
\ifdefined\pdfmapfile\pdfmapfile{+dstroke.map}\fi
\newcommand{\ind}[1]{\mathds{1}\!\left(#1\right)}
\newtheorem{proposition}{Proposition}
\usepackage[capitalize,noabbrev]{cleveref}
\crefname{proposition}{Proposition}{Propositions}
\usepackage{xcolor}
\usepackage{array}
\usepackage{algorithm}
\usepackage{algorithmic}
\graphicspath{{figures/}}

\newcommand{\bench}{\textsc{AMS-LayoutBench}}
\newcommand{\ReleaseTaskCount}{18}
\newcommand{\MinimumDeviceCount}{61}
\newcommand{\MaximumDeviceCount}{4{,}696}
\newcommand{\MedianDeviceCount}{719}
\newcommand{\RolloutAttempts}{216}
\newcommand{\RolloutPhysical}{125}
\newcommand{\RolloutNominal}{77}
\newcommand{\RolloutFull}{39}

\newcommand{\ResolutionRows}{%
Binary verdict & $0$ & $1$ & 20 \\
Physical pass & $0.2b$ & $1$ & 59 \\
Graded function & $0.2b+0.3f$ & $1$ & 83 \\
Graded DRC/LVS & $0.2DL+0.3f$ & $1$ & 111 \\
Full reward & $0.2DL+0.3f$ & $0.5+0.5Q$ & 131 \\
}
\newcommand{\FailureRows}{%
GPT-6.2 Astra & 0 & 0 & 5 & 19 & 1 & 29 & 18 & 13 & 12 \\
MiniMax M4 & 0 & 16 & 20 & 8 & 1 & 9 & 10 & 6 & 5 \\
GLM-5.4 & 4 & 36 & 10 & 4 & 0 & 0 & 3 & 0 & 0 \\
Qwen4 Max & 1 & 34 & 13 & 5 & 0 & 1 & 3 & 1 & 1 \\
}
\newcommand{\ReferenceRows}{%
\texttt{audio-dac-driver} & 11 & 4 & 0 & 0 \\
\texttt{current-dac-8bit} & 9 & 2 & 2 & 0 \\
\texttt{opamp-high-gbw} & 11 & 2 & 1 & 0 \\
\texttt{sample-hold} & 8 & 3 & 1 & 0 \\
\texttt{switched-cap-2to1-converter} & 10 & 4 & 3 & 0 \\
}

\icmltitlerunning{\scalebox{0.85}{AMS-LayoutBench}}

\begin{document}

\twocolumn[
  \icmltitle{\bench{}: Graded Physical Verification and Mismatch-Aware Evaluation of LLM Agents for Analog and Mixed-Signal Circuit Layout}

  \begin{icmlauthorlist}
    \icmlauthor{Tianrun Gou}{pipeline}
    \icmlauthor{Qingyao Yang}{hku}
    \icmlauthor{Vincent Xu}{pipeline}
    \icmlauthor{Charles Chen}{pipeline}
    \icmlauthor{Kevin Li}{pipeline}
    \icmlauthor{Bei Yu}{cuhk}
    \icmlauthor{Ngai Wong}{hku}
    \icmlauthor{Elvis Zhang}{pipeline}
  \end{icmlauthorlist}
  \icmlaffiliation{pipeline}{Pipeline Lab}
  \icmlaffiliation{hku}{The University of Hong Kong}
  \icmlaffiliation{cuhk}{The Chinese University of Hong Kong}
  \icmlkeywords{physical verification, analog layout synthesis, local random mismatch, spatial gradients, language model agents, electronic design automation, benchmarks}

  \vskip 0.3in
]

\printAffiliationsAndNotice{}

\begin{abstract}
Binary verification gives no credit for repairing a broken
connection if another remains open. Nominal simulation can
miss failures under device mismatch. We introduce \bench{}, a benchmark
for language model agents on 18 fixed analog and mixed-signal
netlists in SKY130. We score design rule compliance at individual
locations and connectivity on the extracted circuit graph. In
controlled tests on all 18 netlists, reconnecting a gate raised
the connectivity score in 98.6\% of cases where other connections
remained open. For layouts that pass physical verification,
paired simulations isolate the effect of spatial gradients at
fixed local mismatch. Across 216 attempts by four agents,
\RolloutFull{} of the \RolloutNominal{} layouts that passed
without mismatch also passed under mismatch. Even with three
attempts per circuit, each agent solved at least one third
fewer circuits under mismatch.
\end{abstract}

\section{Introduction}
\label{sec:intro}
Large language model (LLM) agents now assist with both digital and
analog chip design. In digital design, they translate specifications
into register-transfer-level (RTL) code and run tools for synthesis,
placement and routing~\citep{rtllm,rtl2gds}. In analog design, they
propose circuit topologies, size transistors and refine layouts using
simulation feedback~\citep{analogcoder,longhorizonanalog,pexloop}.
In both domains, agents must preserve a circuit's intended behavior
as they translate its schematic into a physical layout.

In analog layout, agents place and connect devices to meet both
fabrication rules and electrical specifications.
\mbox{IC-Atlas}~\citep{icatlas} lets agents choose circuit topologies and
device sizes for its analog tasks. ICLayout-Bench and AnalogLayoutWorld
provide a netlist that fixes the devices, their sizes and their
connections~\citep{iclayoutbench,analoglayoutworld}. They use
design rule checking (DRC) to verify the geometry and layout-versus-schematic
(LVS) comparison to verify that the extracted circuit
matches the netlist. Post-layout simulation tests whether the
circuit operates correctly and measures its performance.

\textbf{What do conventional verification protocols fail to reveal about the capabilities of analog layout agents?}
First, binary DRC and LVS outcomes obscure how much of a design an
agent implemented correctly. One disconnected terminal
and widespread miswiring both fail LVS. Second, a nominal pass cannot
tell us how well an agent's layout tolerates device mismatch.
Nominally identical devices differ because of local random variation
and spatial gradients across the chip~\citep{pelgrom1989,hastings2006}.
None of these three benchmarks scores submitted layouts under local
mismatch or spatial gradients (\cref{tab:benchmark-features,app:concurrent}).

\begin{figure*}[t]
\centering
\includegraphics[width=\textwidth]{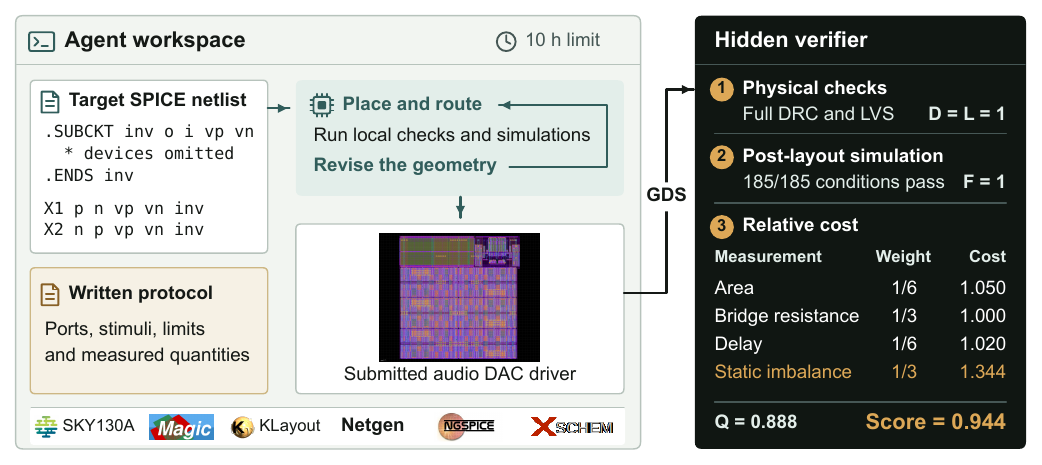}
\caption{\textbf{What the agent sees and what the verifier measures.}
Each attempt receives a fixed netlist. The SPICE excerpt shows two
instances of one inverter subcircuit in the audio digital-to-analog converter (DAC) driver, with abbreviated
names. The agent writes its own checks and submits a GDSII file. The
verifier scores geometry and connectivity, then simulates layouts that
pass strict physical verification. The inset shows a submission that
passes both physical checks and all 185 functional conditions. Its
worst static imbalance has a relative cost of 1.344 against the
reference, and its overall reward is 0.944
(\cref{sec:reward,app:tasks}).}
\label{fig:architecture}
\end{figure*}

To evaluate whether agents can translate schematics into physically
valid layouts that meet electrical specifications under device
variation, we introduce \bench{}. Across 18 analog and mixed-signal
tasks in SKY130, agents use layout and simulation tools to implement
fixed transistor-level netlists. An independent verifier extracts
the circuit and device positions from each submitted GDSII layout
(\cref{fig:architecture}).
It uses this geometry to grade physical errors and model device
variation.

\begin{table}[t]
\caption{DRC/LVS feedback and device variation in layout scoring.
A cross marks a feature absent from scoring. SA/SB denote the
gate-to-diffusion-edge distances extracted from the layout.}
\label{tab:benchmark-features}
\centering\small
\setlength{\tabcolsep}{1.5pt}
\renewcommand{\arraystretch}{1.08}
\begin{tabular*}{\columnwidth}{@{\extracolsep{\fill}}lcccc@{}}
\toprule
Benchmark & \shortstack{Physical\\feedback} & \shortstack{Local\\mismatch}
 & \shortstack{Spatial\\gradient} & SA/SB\\
\midrule
ICLayout-Bench & Binary & $\times$ & $\times$ & $\times$\\
AnalogLayoutWorld & Binary & $\times$ & $\times$ & $\times$\\
IC-Atlas (analog) & Pass gate & $\times$ & $\times$ & $\times$\\
\midrule
\textbf{AMS-LayoutBench} & \textbf{Graded} & $\checkmark$ & $\checkmark$ & $\checkmark$\\
\bottomrule
\end{tabular*}
\end{table}

We extend conventional verification in two ways. First, we quantify
partial correctness even for layouts that fail physical verification.
We multiply the fraction $D$ of sites that satisfy design rules by
$L$, the degree of agreement between the extracted circuit and the
target netlist. Only layouts that pass all physical checks proceed
to simulation.

\begin{figure*}[t]
\centering
\includegraphics[width=\textwidth]{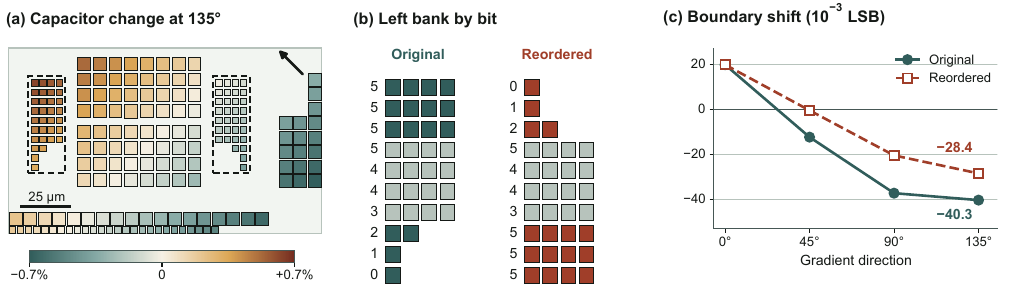}
\caption{\textbf{A controlled placement change in the 12-bit
successive-approximation register analog-to-digital converter (SAR ADC).}
(a) Each rectangle marks two stacked capacitors at their layout coordinates.
Color gives the fractional capacitance perturbation at $100$ ppm/$\mu$m along
the arrow. The dashed boxes mark the two banks we edited.
(b) We exchanged three pairs of rows in each bank and reconnected the same circuit.
Numbers identify bits in the left bank. Gray rows stayed in place.
(c) This controlled experiment disables local mismatch. Both layouts select code
2115. We subtract each layout's zero-field decision boundary. Lines join
measured directions. The maximum absolute shift at this code falls by 29.4\%.
This comparison varies the reference geometry under a fixed netlist.}
\label{fig:sar}
\end{figure*}

Second, we use paired simulations to measure robustness to device
mismatch. A gradient affects matched devices according to their
relative positions (\cref{fig:sar}). We simulate each extracted
circuit with and without spatial gradients at the device coordinates,
holding local offsets and operating conditions fixed.

Our main contributions are as follows.
\begin{itemize}
\item \textbf{Graded physical verification.}
We score geometry and connectivity on a 0--1 scale. Across
256 variants of a five-transistor amplifier, all 840 repairs
that left both DRC and LVS failing raised the score.
\item \textbf{Mismatch-aware electrical evaluation.}
Under local mismatch and spatial gradients, we check whether each
circuit meets its specifications and record the worst observed
value of its designated performance metric.
Paired simulations hold local offsets fixed to isolate the effect
of each gradient.
\item \textbf{Limits of nominal testing.}
Our analysis of 216 rollouts shows that nominal tests overstate
the range of circuits agents can implement under device mismatch,
even with three attempts per circuit.
\end{itemize}

\section{Related Work}
\label{sec:related}

\paragraph{Analog layout automation.}
ALIGN and MAGICAL synthesize layouts from netlists~\citep{align,magical}.
LLM agents can compose placement tools~\citep{lamp2026}, write
layout generators~\citep{glayout,templatelayout} and refine them
through simulation~\citep{pexloop}. Broader analog design tasks
allow device sizing~\citep{analoggym}, topology selection~\citep{longhorizonanalog}
or circuit revisions after parasitic extraction~\citep{yoshioka2026}.
Nine of our source circuits also appear in IC-Atlas~\citep{icatlas},
where agents choose topology and sizing. \bench{} fixes both to
isolate layout decisions.

\paragraph{Physical verification metrics.}
PostEDA-Bench evaluates DRC repair~\citep{posteda}, and
\mbox{Image2Net} measures netlist reconstruction error using edit
distance~\citep{image2net2025}. ICLayout-Bench requires physical
and functional checks to pass before scoring performance~\citep[Eq.~(1)]{iclayoutbench}.
AnalogLayoutWorld scores matching and routing but retains binary
DRC and LVS outcomes~\citep[Eqs.~(1)--(3)]{analoglayoutworld}.
We grade rule compliance and netlist agreement jointly while
requiring a strict physical pass for simulation.
\Cref{app:scoring-comparison} compares the scoring rules.

\paragraph{Device mismatch modeling.}
Analog placement algorithms use symmetry and common-centroid
constraints to mitigate mismatch~\citep{ma2011constraints}.
Linear spatial gradients provide a physical interpretation of
the distance term in Pelgrom's mismatch model~\citep{pelgrom1989,linares2007tcad}.
Our paired simulations isolate the effect of these gradients
at the extracted device coordinates by holding local offsets fixed
(\cref{app:matching}).

\paragraph{Test coverage in agent evaluation.}
In code generation, EvalPlus shows that stronger tests reduce
pass rates for the same programs~\citep{evalplus2023}.
Nine of 40 AnalogLayoutWorld tasks use mismatch or Monte Carlo tests
to qualify the source netlist. Those tests exclude the agent's
placement~\citep{analoglayoutworld} (\cref{tab:concurrent}).
We compare each agent's circuit coverage with and without mismatch
on the same submitted layouts.

\section{Benchmark Tasks}
\label{sec:bench}

\subsection{Layout Design from a Netlist}
The agent receives a transistor-level SPICE netlist and a written
test protocol. It must preserve the topology, device models and sizes
while choosing placement, diffusion sharing and routing.
A separate verifier extracts the circuit from the submitted GDSII
file (\cref{fig:architecture}).

Let $G_r$ and $G_x$ denote the connectivity graphs of the target SPICE
netlist and the submitted layout, respectively. We extract device
connectivity from the layout, flatten both circuits, and expand device
fingers and multiplicities before LVS series or parallel reductions.
Each graph has the form
\begin{equation}
 G=(V,W,\mathcal E,\kappa,\rho,\pi),\quad \mathcal E\subseteq V\times W.
 \label{eq:circuit-graph}
\end{equation}
A vertex $v\in V$ is one elementary device. Its type $\kappa(v)$
records the model and normalized dimensions. Each $w\in W$ is a net
incident to a device terminal or a required port. An edge $(v,w)\in\mathcal E$
records attachment. Its label $\rho(v,w)$ is the multiset of terminal
roles tied there. For example, a gate tied to a drain gives one edge
with two roles. Interchangeable terminals share a role as permitted by
the device model. Let $P$ be the required port names. The map
$\pi\colon P\rightharpoonup W$ records their extracted net attachments.
The target binds every required port. A submitted layout may leave
some ports unbound.

Graph agreement requires bijections on devices and nets that preserve
device types, terminal roles with multiplicity, and named port
attachments (\cref{app:lvs-proof}). The physical gate also checks the
layout geometry (\cref{sec:physical-verification}). Layouts that pass
proceed to electrical simulation. Internal net names may differ.
Even when the graphs agree, layout geometry determines parasitic
loading and the positions at which devices experience a spatial gradient.

\subsection{Task Collection}
\begin{figure*}[t]
\centering
\includegraphics[width=\textwidth]{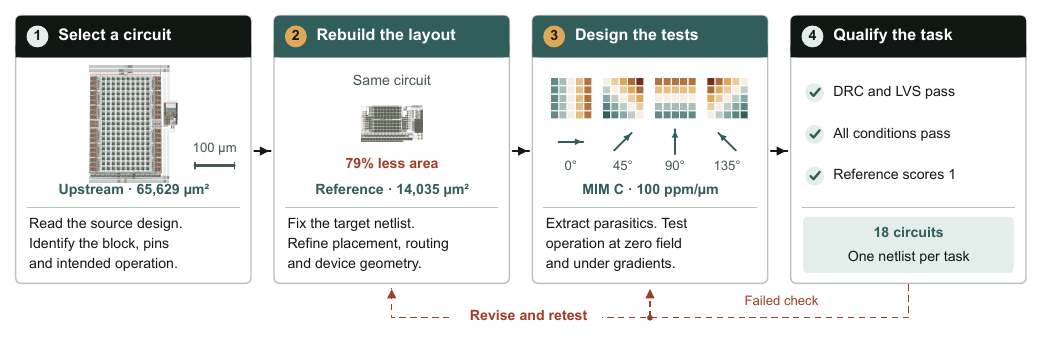}
\caption{\textbf{Task package and reference checks.}
The first two panels show the public 12-bit SAR ADC~\citep{src-adc3v}
and the benchmark reference at the same scale. The reference passes DRC,
LVS and the electrical checks. The third panel illustrates the four
directions of the capacitance gradient.}
\label{fig:collection}
\end{figure*}

We select public SKY130 circuits with a human layout and enough
documentation to verify their operation. For each circuit we check
the netlist, define the port interface and specify post-layout tests.
The reference layout for each task passes the same physical and
electrical checks as agent submissions, including all mismatch tests.
\Cref{fig:collection} illustrates how we prepare the 12-bit SAR ADC task.

The \ReleaseTaskCount{} circuits in \cref{tab:tasks} span
data conversion, analog building blocks, power management, clock generation,
and I/O drivers. Expanding multiplicities and fingers gives
\MinimumDeviceCount{} to \MaximumDeviceCount{} sized devices per
netlist (median \MedianDeviceCount{}). In the 12-bit SAR ADC task,
the agent lays out the analog core. The testbench drives the twelve
DAC control bits and observes the comparator output. The verifier
measures the resulting code boundaries (\cref{tab:field-readouts}).

\subsection{Agent Workspace}
Each Harbor task~\citep{harbor} provides an offline workspace with
the SKY130A process kit, Magic~8.3.710~\citep{magic},
ngspice~42, KLayout, Xschem and Netgen. The workspace
and the separate verifier use identical binaries and the same
SKY130A rules. We withhold the reference layout and its measurements.

Each task specifies the order of verification, test conditions,
limits and relative weights of the performance metrics. Agents can
write checks and run simulations in the workspace. Only the verifier
has access to the executable tests.

\section{Evaluation Protocol}
\label{sec:evaluation}
We score submissions in three stages. The physical score measures
rule compliance and netlist agreement. Layouts that pass strict
physical verification earn credit for functional checks. Those that
pass every functional check also receive a performance and area
score. We report these outcomes alongside the weighted total
(\cref{sec:reward}).

\subsection{Fine-Grained Physical Verification}
\label{sec:physical-verification}
We score design-rule compliance with $D$ and netlist agreement with $L$.
Strict physical verification requires DRC and Netgen LVS passes,
valid physical port attachments, exact device inventory, and all
task-specific physical checks. It also requires a complete match
of the expanded graphs in \cref{eq:circuit-graph}. Layouts that
pass have $D=L=1$ before rounding and proceed to post-layout
simulation (\cref{sec:lde}).

\paragraph{Design-rule checking.}
The geometric score $D$ measures the fraction of rule locations
that pass. Let $\mathcal S_x$ be the disjoint union of checked locations
across tools and rules, and $v_x(s)$ the violation indicator. With
$N=|\mathcal S_x|$ and $B=\sum_s v_x(s)$,
\begin{equation}
 \boxed{D(x)=\underset{s\sim\mathrm{Unif}(\mathcal S_x)}{\mathbb E}
       [1-v_x(s)]=1-\frac{B}{N}.}
 \label{eq:drc-credit}
\end{equation}
Each rule counts a location once even if it generates several markers
there. We set $D=1$ for $N=0$.

\begin{figure*}[t]
\centering
\includegraphics[width=\textwidth]{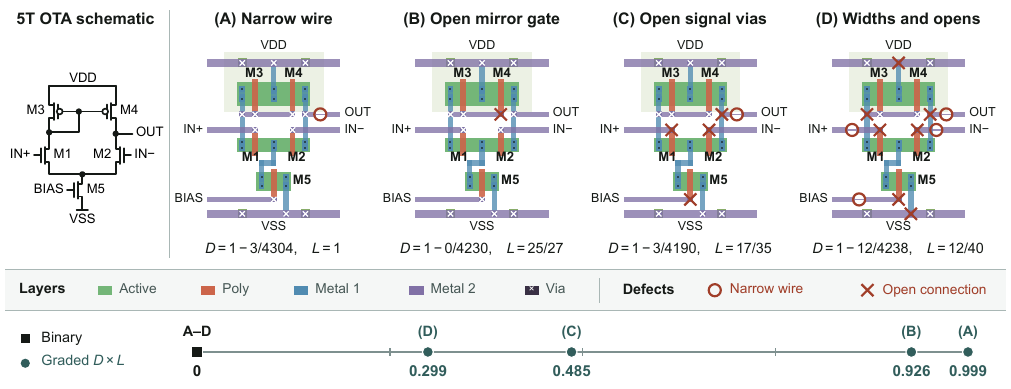}
\caption{\textbf{Four physical failures in a five-transistor OTA.}
A has a narrow output wire. In B, a missing via disconnects the gate
of M4 from the current mirror. C combines A's narrow wire with opens
at the inputs, output, and bias. D also disconnects the mirror and
supply feeds and has four narrow wires. Of the $N$ rule locations
checked by Magic and KLayout for each layout, $B$ fail, giving $D=1-B/N$.
In panel D, 12 of 4{,}238 locations fail the width check, and 12 of 40
terminal and port incidences in the union match. Binary verification
assigns zero to all four layouts. The product $DL$ distinguishes all four.}
\label{fig:physical-checks}
\end{figure*}

\paragraph{Layout-versus-schematic comparison.}
We compare the graphs in \cref{eq:circuit-graph} using two Jaccard
similarities, one for the devices and one for their connections.
The multiset $\mathcal D_i$ lists device types in $G_i$.
A single correspondence $\phi$ partially matches devices and nets
one-to-one. Device matches preserve types, and port matches preserve
names. At the verified pairing $\widehat\phi$, $\mathrm{TP}$ counts
supported terminal and port matches (\cref{app:lvs-proof}).
Unmatched submitted and target incidences count as $\mathrm{FP}$ and
$\mathrm{FN}$, respectively. We report
\begin{equation}
 \boxed{L=
 \frac{|\mathcal D_r\cap\mathcal D_x|}{|\mathcal D_r\cup\mathcal D_x|}
 \cdot\frac{\mathrm{TP}}{\mathrm{TP}+\mathrm{FP}+\mathrm{FN}}.}
 \label{eq:physical-progress}
\end{equation}
\Cref{fig:physical-checks} shows four physical failures on the same
five-transistor operational transconductance amplifier (OTA).
Multiset intersection and union take the smaller and larger counts
per type. A miswired terminal can contribute both an omission and
an addition. \Cref{app:lvs-proof} gives the matching conditions.
The target netlist suffices to compute $L$ without a reference layout.
Netgen can merge parallel devices and accept additional assignments
(\cref{app:lvs-proof}). An empty layout matches no devices.

\subsection{Mismatch-Aware Post-Layout Performance Evaluation}
\label{sec:grader}
\label{sec:lde}
After strict physical verification, we evaluate the extracted circuit
with local random mismatch and spatial gradients. We use the same
extraction for the candidate and reference layouts. Each task specifies whether
to include wire resistance (\cref{tab:tasks}). We audit capacitance
accounting and select one attachment per port
(\cref{sec:extraction}). Even without perturbations,
the extracted gate-to-diffusion distances SA and SB affect threshold
voltage and mobility through BSIM4~\citep{bsim4}.

\paragraph{Local random mismatch.}
We generate eight fixed draws of local offsets from the SKY130
device models, two per gradient direction. One draw per direction
covers the operating points specified for each field and the other
covers a nominal subset (\cref{app:matching}).

\paragraph{Spatial gradients.}
We apply a linear field to one device class $c$ at a time.
The perturbation of device $i$ and the difference between
devices $i$ and $j$ in that class are
\begin{equation}
 \begin{aligned}
 d_i(\theta)&=G_c\,\mathbf u_\theta^\top(\mathbf x_i-\bar{\mathbf x}_c),\\
 d_i(\theta)-d_j(\theta)&=G_c\,\mathbf u_\theta^\top(\mathbf x_i-\mathbf x_j).
 \end{aligned}
 \label{eq:related-gradient}
\end{equation}
Here $\mathbf x_i$ is the device centroid from the GDS,
$\bar{\mathbf x}_c$ is the class mean, $G_c$ is the field strength
and $\mathbf u_\theta=(\cos\theta,\sin\theta)^\top$.
For devices a distance $\ell_{ij}$ apart, the mean squared shift
difference over the four test directions is $G_c^2\ell_{ij}^2/2$.
\Cref{app:matching} relates this dependence to Pelgrom's model
and explains the choice of field strengths.
For MOS fingers we add $d_i(\theta)$ to threshold voltage with
$G_c=4\,\mu\mathrm{V}/\mu\mathrm{m}$. For poly resistors and
metal--insulator--metal (MIM) capacitors we multiply the device
value by $1+d_i(\theta)$ with $G_c=100$ ppm/$\mu$m.
We test $0^\circ$, $45^\circ$, $90^\circ$ and $135^\circ$.

\paragraph{Paired mismatch tests.}
For each draw we simulate the extracted circuit in ngspice with
the field off and then with the assigned fields on. The local offsets
and operating points stay fixed within each pair. We include one
control without mismatch. Each circuit's designated performance
metric takes its worst value across all settings, including the
control (\cref{eq:worst-operating}).

\paragraph{Controlled placement example.}
In \cref{fig:sar}, we swap rows of capacitors in a 12-bit SAR ADC
and keep its netlist fixed. Both layouts pass the electrical checks and have the same
area ($14{,}035.42\,\mu\mathrm{m}^2$) and worst nominal boundary error
($0.545$ least significant bits, LSB). Swapping the rows changes how
capacitance errors add within each bit. Across four tested gradient
directions, the maximum absolute shift at code 2115 falls from $0.0403$
to $0.0284$ LSB, a reduction of $29.4\%$.

\subsection{Staged Reward}
\label{sec:reward}
We combine the physical scores from \cref{sec:physical-verification}
with post-layout measurements from \cref{sec:lde}. A layout earns
functional credit $F$ after a strict physical pass. Layouts that satisfy
every functional requirement can also earn performance credit $Q$ based
on electrical measurements and area.

\paragraph{Functional credit.}
We weight operating conditions equally, regardless of how many
requirements each contains.
Each of $K$ operating conditions has $m_k$ distinct requirements.
A condition specifies the stimulus, load, process, temperature,
local draw and spatial field (\cref{sec:lde}). Let $a_{kj}$ be one if requirement
$j$ passes and zero otherwise. Then
\begin{equation}
 F=\frac{1}{K}\sum_{k=1}^{K}\frac{1}{m_k}\sum_{j=1}^{m_k}a_{kj}.
 \label{eq:condition-credit}
\end{equation}
Thus $F=1$ exactly when every requirement passes in every condition.
Each spatial field contributes its own conditions, and a test family's
weight in $F$ is proportional to its condition count. A failed
requirement lowers the credit for its condition. A missing candidate
observation fails its requirement. Equivalent tests, repeated samples
of one requirement and the two bounds of an interval count as one
requirement. Passing three of four checks in one condition and both
checks in a second gives $F=(3/4+1)/2=7/8$.

\paragraph{Performance credit.}
Each circuit designates one performance metric for evaluation
across mismatch settings. Let $\Omega_d$ index its operating points without mismatch,
with local mismatch alone, and with local mismatch and a spatial field.
Let $h_d(X,\omega)$ denote the physical measurement
of layout $X$ at point $\omega$. For a target $t_\omega$, a typical
choice is the absolute error $|y_X(\omega)-t_\omega|$. For example,
the phase-locked loop (PLL) target follows the programmed divider. Define
\begin{equation}
 W_d(X)=
 \begin{cases}
 \displaystyle\max_{\omega\in\Omega_d} h_d(X,\omega)
    & \text{for a cost},\\[2pt]
 \displaystyle\min_{\omega\in\Omega_d} h_d(X,\omega)
    & \text{for a benefit}.
 \end{cases}
 \label{eq:worst-operating}
\end{equation}
This rule preserves pointwise dominance. Improving any subset of
measurements without worsening the rest cannot lower credit on that
axis. A layout with a constant but large error still incurs that error.
Other axes retain their specified conditions (\cref{tab:field-readouts}).

The leaderboard uses one reference layout per circuit for all
models and attempts. Each reference passes the same physical and functional checks as agent
submissions. For the designated axis, set $x_d=W_d(X)$ and $o_d=W_d(O)$ for
submission $X$ and reference $O$. Their worst points may differ.
For other axes use their respective task measurements. Require
$o_d>0$. Let $I_d(o)=[0.99o,1.01o]$ for electrical quantities and
$I_d(o)=\{o\}$ for area. Project $x_d$ onto this interval,
$b_d=\Pi_{I_d(o_d)}(x_d)$. The relative cost on axis $d$ is
\begin{equation}
 z_d =
 \begin{cases}
 x_d/b_d & \text{for a cost},\\
 b_d/x_d & \text{for a benefit}.
 \end{cases}
 \label{eq:ratio}
\end{equation}
Inside the band, cost is one. Costs below one indicate improvement
over the reference. A valid zero error has zero cost.
We compute directly in costs so this case needs no additive constant
or cap (\cref{app:aggregation-details}).

\paragraph{Combined reward.}
We retain the three stage scores and combine them only when a
comparison requires one number. As in code evaluation, correctness
determines which performance results count~\citep{rtllm,kernelbench}.
Let $\mathcal P$ contain layouts that pass strict physical verification
(\cref{sec:physical-verification}). Let
$\mathcal F=\{X\in\mathcal P:F(X)=1\}$.
The indicator $\ind{E}$ equals one when $E$ holds and zero otherwise.
Unavailable terms contribute zero. We assign the zero vector to
invalid submissions, inconsistent resistor masks and prohibited
supply shorts. Tool failures require review.

With positive axis weights $w_d$, the performance score of a
qualified layout is
\begin{equation}
 Q=\frac{\sum_d w_d}{\sum_d w_d z_d}.
 \label{eq:harmonic}
\end{equation}
Equivalently, $Q$ is the reciprocal of the weighted mean relative cost.
A missing or invalid candidate measurement gives $Q=0$. Write
$p_d=w_d/\sum_j w_j$ for each axis's share of the total weight.
The positive area term ensures $Q\leq 1/(p_{\rm area}z_{\rm area})$.
Improving a single axis $d$ from parity can save at most $p_d$ of
the reference cost, however large its factor becomes.

We combine the stages by linear scalarization~\citep{yang2019preferences}.
The weights $\boldsymbol{\alpha}=(\alpha_{\rm phys},\alpha_{\rm func},
\alpha_{\rm perf})^{\mathsf T}$ are positive and sum to one.
\begin{equation}
 R_{\boldsymbol{\alpha}}(X)=
 \boldsymbol{\alpha}^{\mathsf T}
 \underbrace{\begin{bmatrix}
 D(X)L(X)\\[2pt]
 \ind{X\in\mathcal P}\,F(X)\\[2pt]
 \ind{X\in\mathcal F}\,Q(X)
 \end{bmatrix}}_{\mathbf{s}(X)}
 \label{eq:staged-reward}
\end{equation}
The gates in $\mathbf{s}(X)$ are fixed by the task. The weights
specify how we summarize progress. For the reported statistics we
use $\boldsymbol{\alpha}=(0.2,0.3,0.5)^\top$ and abbreviate the
result by $R$. A fully functional layout earns 0.5 before quality.
Matching the reference on every axis brings the total to one.
A submission can exceed one.

Each task specifies the relative weights of its electrical metrics.
Area receives a weight of 0.5 in every task.
\Cref{tab:field-readouts} gives the weights of the metrics scored
across mismatch settings.

\begin{table*}[t]
\centering
\caption{Model leaderboard under the full protocol across 18 circuits.
Each mean uses all 54 attempts per model. Optimization averages the gated
score $Q$ before stage weighting (\cref{eq:staged-reward}). Cost uses public
token prices in USD. Turns count distinct model responses with reported
token usage.}
\label{tab:leaderboard}
\newcommand{\RolloutLeaderboardRows}{%
GPT-6.2 Astra & 100.0 & 53.7 & 0.4203 & 0.704 & 95.79 & 590.0 \\
MiniMax M4 & 70.4 & 16.7 & 0.1269 & 0.415 & 13.95 & 860.6 \\
GLM-5.4 & 25.9 & 0.0 & 0.0000 & 0.230 & 62.99 & 1383.8 \\
Qwen4 Max & 35.2 & 1.9 & 0.0013 & 0.211 & 24.07 & 1329.2 \\
}

\small
\setlength{\tabcolsep}{3pt}
\begin{tabular*}{\textwidth}{@{\extracolsep{\fill}}lrrrrrr@{}}
\toprule
 & \multicolumn{3}{c}{Stage results} & & \multicolumn{2}{c}{Mean per attempt}\\
\cmidrule(lr){2-4}\cmidrule(l){6-7}
Model & Physical pass (\%) & Functional pass (\%) & Mean $Q$ & Mean $R$ & Cost (USD) & Turns\\
\midrule
\RolloutLeaderboardRows
\bottomrule
\end{tabular*}
\end{table*}

\section{Experiments and Analysis}
\label{sec:experiments}\label{sec:results}

\subsection{Model Results}
\label{sec:leaderboard}
\Cref{tab:leaderboard} reports results on 18 circuits for GPT-6.2
Astra~\citep{openai2026gpt62astra}, MiniMax M4~\citep{minimax2026m4},
GLM-5.4~\citep{zai2026glm54}, and Qwen4 Max~\citep{qwen2026qwen4max}.
Each model has three ten-hour attempts per circuit in Codex CLI
0.164.0 with maximum reasoning effort (\cref{app:compute}).
We count all \RolloutAttempts{} attempts, including five without a
submission.

GPT-6.2 Astra passed physical verification on all 54 attempts
and every electrical check on 29. MiniMax M4 passed all checks on
nine attempts, Qwen4 Max on one and GLM-5.4 on none. GLM outranks
Qwen by mean reward despite fewer physical and functional passes.
Their physical scores help explain this reversal.

\paragraph{Where do attempts fail?}
Of the 211 submitted layouts, 86 failed physical verification.
Of the \RolloutPhysical{} that passed, 48 failed electrical tests
without mismatch and 38 failed only under mismatch.
Physical verification accounted for 36 of GLM's 54 failed attempts
and 34 of Qwen's 53. MiniMax failed most often in electrical tests
without mismatch (20 attempts). Of Astra's 25 failures, 20 appeared
only under mismatch (\cref{tab:outcomes}).

\subsection{What Does Partial Physical Credit Distinguish?}
\label{sec:model-physical-resolution}
\paragraph{Does a repair improve the score?}
We test this directly with two controls, separate from the
agent runs. On the OTA in \cref{fig:physical-checks}, we vary
four signal vias and four wire widths independently. We verify
all 256 layouts. All 1,024 single repairs raise $DL$, while
only eight turn a strict failure into a pass. In 840 pairs,
both layouts fail both DRC and LVS. All 420 via restorations
in this subset raise $DL$ by more than 0.05. The 420 width
repairs give smaller increases. Even across
different width violations, the layout with fewer missing vias
always scores higher.

We also disconnect four gate terminals on distinct nets in
each expanded target graph and reconnect them one at a time.
With four sequences per circuit, 213 of 216 reconnections
that leave at least one open raise $L$. Comparing different
sequences on the same circuit, $L$ ranks the graph with fewer
opens higher in 95.6\% of pairs (\cref{app:drc-controls}).

\begin{table}[t]
\centering\small
\caption{Strict physical pass rate and mean fine-grained score on the 18
circuits, with three attempts per circuit and model. Both range from 0 to 1.}
\label{tab:model-physical-resolution}
\begin{tabular}{@{}lrr@{}}
\toprule
Model & Physical pass rate & Mean $DL$ \\
\midrule
GPT-6.2 Astra & 1.0000 & 1.0000 \\
MiniMax M4    & 0.7037 & 0.8285 \\
GLM-5.4       & 0.2593 & 0.7902 \\
Qwen4 Max     & 0.3519 & 0.6171 \\
\bottomrule
\end{tabular}
\end{table}

\paragraph{Agent submissions.}
\Cref{tab:model-physical-resolution} compares the strict pass rate
with mean $DL$. On the power-on reset task, GLM and Qwen
failed physical verification on all three attempts each.
GLM always passed LVS but failed DRC.
Two Qwen layouts used unsupported geometry and earned zero.
Mean $DL$ was 0.9936 for GLM and 0.3330 for Qwen.

The primary reasons for 86 rejections were DRC violations (50),
resistor-mask discrepancies (14), unsupported substrate cuts (13),
supply shorts (5), LVS mismatches (3) and an inventory mismatch (1).
Of 184 layouts with both verdicts, 55 failed DRC, all with
$D>0.95$. Of 20 Netgen LVS failures, 15 earned partial
connectivity credit and five had supply shorts. One further
layout passed Netgen but failed the inventory check.

\begin{table*}[t]
\centering\small
\caption{Ablation of local mismatch and spatial gradients. Functional pass
counts cover the 125 layouts that pass physical verification.
Model columns report mean gated optimization $Q$ and total reward $R$ over
all 54 attempts per model.}
\label{tab:gradient-ablation}
\newcommand{\AblationModelHeadings}{\multicolumn{2}{c}{GPT-6.2 Astra} & \multicolumn{2}{c}{MiniMax M4} & \multicolumn{2}{c}{GLM-5.4} & \multicolumn{2}{c}{Qwen4 Max}}
\newcommand{\AblationNoMismatchScores}{0.6290 & 0.811 & 0.2138 & 0.455 & 0.0251 & 0.243 & 0.0361 & 0.229}
\newcommand{\AblationLocalScores}{0.4346 & 0.712 & 0.1374 & 0.422 & 0.0000 & 0.229 & 0.0013 & 0.211}
\newcommand{\AblationFullScores}{0.4203 & 0.704 & 0.1269 & 0.415 & 0.0000 & 0.230 & 0.0013 & 0.211}

\setlength{\tabcolsep}{2.5pt}
\begin{tabular*}{\textwidth}{@{\extracolsep{\fill}}lc*{8}{r}@{}}
\toprule
 & & \AblationModelHeadings \\
\cmidrule(lr){3-4}\cmidrule(lr){5-6}\cmidrule(lr){7-8}\cmidrule(l){9-10}
Test setting & Functional passes
 & $Q$ & $R$ & $Q$ & $R$ & $Q$ & $R$ & $Q$ & $R$ \\
\midrule
w/o mismatch & 77 & \AblationNoMismatchScores \\
Local mismatch only & 41 & \AblationLocalScores \\
Local + gradients & 39 & \AblationFullScores \\
\bottomrule
\end{tabular*}
\end{table*}

\paragraph{Routing and submission failures.}
MiniMax M4 fixed a stale routing check on its second
wavelet-filter attempt. After rerouting, both DRC tools
reported zero violations, but three nets remained split.
The layout earned $D=1$ and $L=0.9789$. Qwen4
Max spent its first SAR ADC attempt repairing spacing and
shorts. It left routed layouts in the workspace but none
at the submission path, earning zero.

\paragraph{Variation across attempts.}
Group-relative methods center rewards within a group of
attempts~\citep{shao2024grpo}. We measure the range of the
weighted physical score in each model's three attempts per
circuit. Of 72 groups, 32 always passed physical verification,
21 mixed passes and failures, and 19 always failed.

A weighted gap above 0.01 corresponds to a gap above 0.05
on the unit scale. Binary credit separates the 21 mixed groups.
With $0.2DL$, 15 mixed groups and 12 all-failure groups
clear the threshold, for 27 in total.
\Cref{tab:physical-components} compares the four combinations
of binary and graded DRC and LVS on both tests.

\paragraph{Effect on mean reward.}
Replacing $DL$ with the binary verdict at fixed electrical
credit changes mean $R$ from 0.230 to 0.123 for GLM and
0.211 to 0.158 for Qwen. Paired circuit bootstrap intervals
for the GLM--Qwen gap are $[-0.05,0.09]$ with $DL$ and
$[-0.13,0.06]$ with binary credit (95\%, 10,000 resamples).

\paragraph{Access to ALIGN.}
Of the 216 main attempts, nine by Qwen4 Max serve as controls.
In nine additional attempts on the same three circuits, the only
change is access to ALIGN~0.9.8~\citep{align} and its experimental
SKY130 plugin.
Mean $R$ with and without ALIGN is 0.2040
and 0.3483 overall, 0.1999 and 0.4922 on the comparator, 0.1266 and
0.1784 on sample-and-hold, and 0.2856 and 0.3744 on the audio DAC driver.
With ALIGN access, physical passes fall from six to one and functional
passes from one to zero. DRC violations cause seven rejections and a
supply short causes one. Mean weighted functional credit falls from
0.1889 to 0.0285, and mean weighted physical credit rises from 0.1555
to 0.1755. With ALIGN available, Qwen's three custom comparator
layouts pass LVS but fail DRC. All three comparator controls pass
physical verification. This task accounts for two-thirds of the
reward gap. Qwen invokes ALIGN synthesis in one comparator and three
sample-and-hold attempts. The plugin lacks a high-resistance polysilicon
resistor generator and rejects the native MIM capacitor parameters.

\subsection{Which Layouts Fail Under Mismatch?}
\label{sec:gradient-ablation}
We evaluate the same submissions under three nested sets of
conditions (\cref{tab:gradient-ablation}). We start without mismatch,
add eight draws of local offsets, then apply gradients to those
same draws. For each set we recompute $F$ and the worst value
of the designated metric for each layout and its reference.
Mean $Q$ and $R$ include all attempts.

Of \RolloutNominal{} layouts that passed without mismatch, 36
failed with local mismatch alone. Gradients exposed two more
failures, leaving \RolloutFull{} full passes. Mean total reward
across the 216 attempts fell from 0.435 without mismatch to 0.390
under the full protocol.

We repeat the pass count after dropping each of the eight
draws in turn, including its paired gradients. Between 39 and
41 of the 77 layouts still pass. When we omit one circuit
at a time instead, mismatch eliminates at least 41.8\% of
the remaining nominal passes (\cref{app:matching}).

\paragraph{Differences within a circuit.}
On seven circuits, layouts of the same netlist that passed
without mismatch differed in their response to mismatch.
Of the 31 nominal passes on these circuits, 18 passed the
full tests and 13 failed. For example, three of the four
sample-and-hold layouts passed under mismatch
(\cref{tab:gradient-passes}).

Ten comparator layouts passed without mismatch. All ten exceeded
the $\pm1$\,mV input-offset limit with local mismatch alone.
Astra's first comparator passed the agent's independent
241-condition regression with a maximum absolute offset of 0.825\,mV.
On the verifier's test with the inverting input held at 3.12\,V, the
offset rose from $+31.6\,\mu\mathrm{V}$ to $+1.127$\,mV under local
mismatch alone. Both output levels and the supply current
still met their limits at that operating point.

\paragraph{Effect of spatial gradients.}
In its third power-on reset attempt, MiniMax M4 added capacitance to
delay the trip-comparator latch. The agent's simulation with extracted
capacitances passed the startup and brownout checks. In the verifier,
the layout passed the typical-corner supply-ramp test with local
mismatch alone. With the same local offsets, applying a spatial
gradient caused the startup sequence to fail.
In Astra's first 8-bit resistor DAC, internal voltages went out of
range at code 96 under a spatial gradient. The verifier assigned zero
credit to 37 code-sweep conditions and one settling-time condition.
Both layouts lost performance credit. Their rewards fell
from 0.780 to 0.499 and from 0.878 to 0.493, respectively.

Pass counts capture only part of the effect. Among the 39 layouts
that passed every check, the verifier recorded the worst value of
the designated metric under a nonzero gradient for 19, with local
mismatch alone for 15 and without mismatch for five. For example,
in Astra's second time-to-digital converter, adding gradients raised
the worst integral nonlinearity from 0.0636 to 0.0711~LSB
and lowered $R$ by 0.0118.

\paragraph{Circuit coverage.}
We count a circuit as solved under a given test setting if any
of the model's three attempts passes. With mismatch, coverage fell from 18 to 12
circuits for GPT-6.2 Astra, 10 to 5 for MiniMax M4, 3 to 1 for
Qwen4 Max and 3 to 0 for GLM-5.4. Every model solved at least
one third fewer circuits (\cref{tab:outcomes}). Astra passed on
all three attempts for seven circuits, including the SAR ADC core.

\subsection{How Much Does Each Stage Distinguish?}
\label{sec:main-resolution}
We now count individual pairs of attempts within the same 72 groups
as in \cref{sec:model-physical-resolution}. Each group of three attempts
yields three unordered pairs, for 216 pairs in total. We keep the
submitted layouts and measurements fixed and compare five scoring rules
(\cref{tab:main-resolution}). Two attempts are distinguished if
their scores differ by more than 0.01.

\begin{table}[ht]
\centering\small
\caption{Pairs with a score gap above 0.01 out of 216.
A full pass satisfies every physical and electrical check.
$b$ indicates a strict physical pass. We set $f=F$ for a
physical pass and $f=0$ otherwise.}
\label{tab:main-resolution}
\setlength{\tabcolsep}{2pt}
\begin{tabular*}{\columnwidth}{@{\extracolsep{\fill}}lccr@{}}
\toprule
Rule & Failure & Full pass & Pairs\\
\midrule
\ResolutionRows
\bottomrule
\end{tabular*}
\end{table}

The binary verdict separates 20 pairs. Awarding partial credit
through the physical and functional checks separates 111 pairs
even when all full passes tie at one. Scoring performance and
area separates another 20 pairs, bringing the total to 131.

In 62 pairs, both submitted layouts failed physical verification.
Binary credit tied all 62. Weighted $DL$ distinguished 23
pairs, including 20 with one zero score and three of the 31
with two positive scores. Pairs within a group share attempts.

\subsection{What Does a Reference Win Mean?}
\label{sec:reference-win}
Astra's second PLL layout was the only submission with $R>1$ under
the stated weights. Across 113 lock tests, its worst period error was
26.9\,ppm against the reference's 36.4\,ppm.
Lower jitter and power also contributed to a reward of 1.034 despite a
48\% larger footprint.

Jitter receives 40\% of the PLL performance weight and area
receives 20\%. Their relative costs are 0.735 and 1.484,
respectively. Moving 8.5 percentage points of weight from jitter
to area raises the weighted mean cost from 0.937 to just above one,
erasing the win (\cref{eq:harmonic,eq:preference-margin}).

Reference choice also affects how often a layout scores above one.
Eight layouts beat their attempt-specific reference, but only
the PLL beats the common reference for its circuit. Both assignments
yield the same 39 full passes and the same model ranking
(\cref{app:reference-sensitivity}).

\section{Discussion}
\label{sec:discussion}
\textbf{Progress within a failure category.}
Layouts C and D in \cref{fig:physical-checks} both fail DRC
and LVS. Any rule based solely on those two verdicts ties them.
Across the 225 OTA variants that fail both checks, $DL$ ranks
every layout with one missing via above every layout with two,
regardless of which wires are too narrow.

\textbf{Layout quality under mismatch.}
Four layouts of the same sample-and-hold netlist passed nominal
tests, yet one failed under mismatch. Nominal tests can also miss
improvements. In \cref{fig:sar}, swapping rows changed how capacitor
errors combined under a gradient. The worst shift at code 2115
fell while the nominal error stayed the same.

\textbf{Scope and limitations.}
Whether graded feedback improves learning remains open.
Our extraction omits substrate and supply noise~\citep{sky130pdk}.
Yield estimates require calibrated models and more samples.

\section{Conclusion}
\bench{} measures progress while preserving strict physical
verification. In controlled tests on the 18 target graphs,
the connectivity score rose after 213 of 216 gate repairs
that left other connections open. Across agents' attempts,
the physical score range exceeded 0.01 in 21 of 72 groups
with binary credit ($0.2$ for a pass, zero otherwise) and
27 with $0.2DL$.

Paired simulations show why pass counts alone understate the effect
of spatial gradients. Of \RolloutNominal{} layouts that passed
without mismatch, 36 failed with local mismatch alone. Adding
gradients exposed two more failures and produced the worst observed
value of the designated metric for 19 of the \RolloutFull{} layouts
that passed every test.

Even with three attempts per circuit, each agent solved at least
one third fewer circuits under mismatch. Comparing coverage
requires specifying both the attempt budget and the variation
tests a layout must pass.

\section*{Impact Statement}
\label{sec:impact}
Layout automation can shorten design cycles and change engineers'
work. Layouts can expose proprietary circuits~\citep{rajarathnam2020regds}.
We hide reference layouts from agents and withhold verbatim commercial
model traces. We report aggregate results and budgets.

\section*{AI Disclosure Statement}
Coding agents helped adapt source designs, implement and test the
verifier, refine reference layouts, analyze submissions and edit the
manuscript. The authors are
responsible for the evaluation and the manuscript.

\bibliography{refs,training_refs}
\bibliographystyle{icml2027}

\newpage
\appendix
\onecolumn
\raggedbottom

\section{Circuit Inventory}
\begin{table}[!ht]
\caption{The \ReleaseTaskCount{} benchmark circuits. The verifier counts devices
with a model, width and length after expanding fingers and multiplicities.
It excludes diodes and bipolar transistors whose models omit these
dimensions from the instance parameters. Every task also scores
layout area. A star marks the metric scored across mismatch settings
(\cref{tab:field-readouts}). INL and DNL denote integral and differential
nonlinearity. C denotes capacitance extraction. RC includes wire resistance.
C/RC uses RC on selected tests.}
\label{tab:tasks}
\centering
\scriptsize
\setlength{\tabcolsep}{3pt}
\resizebox{\textwidth}{!}{%
\begin{tabular}{@{}lllrcl@{}}
\toprule
Class & Task & Source block & Sized devices & Extract & Electrical metrics \\
\midrule
Data conversion
 & resistor-dac-8bit & rdac3v-8bit~\citep{src-rdac} & 2,374 & C & settling time, glitch, switching energy, INL$^*$ \\
 & current-dac-8bit & vga-matrix-dac~\citep{src-vgadac} & 2,592 & RC & INL$^*$, DNL \\
 & sar-adc-12bit & adc3v-12bit~\citep{src-adc3v} & 2,000 & C & boundary error$^*$, power \\
 & tdc & tt09-analog-tdc~\citep{src-tdc} & 624 & C & LSB size, energy, INL$^*$ \\

\midrule
Analog blocks
 & bandgap-reference & sky130-cw-ip~\citep{src-cw} & 348 & RC & temperature span, reference-voltage error$^*$ \\
 & opamp-high-gbw & opamp-hp~\citep{src-opamp} & 933 & C/RC & phase margin, enable turn-on, input offset$^*$ \\
 & sc-wavelet-filter & fossi-cochlea~\citep{src-cochlea} & 455 & C/RC & clock rise and fall delay, power, stopband rejection$^*$ \\
 & comparator-3v & ccomp3v~\citep{src-ccomp} & 120 & RC & input offset$^*$, delay \\
 & sample-hold & samplehold~\citep{src-sh} & 201 & C & hold pedestal, feedthrough, tracking error$^*$ \\
 & bias-generator & biasgen~\citep{src-biasgen} & 2,036 & C & output-current error$^*$, switching disturbance \\
\midrule
Power management
 & low-dropout-regulator & caravel-ldo~\citep{src-ldo} & 700 & RC & supply feedthrough, load regulation, output-voltage error$^*$ \\
 & power-on-reset & ajc-por~\citep{src-por} & 945 & C & reset and assertion margins, power, trip-voltage error$^*$ \\
 & switched-cap-2to1-converter & SAR-ADC1~\citep{src-saradc1} & 61 & RC & efficiency, output ripple, power, loaded output error$^*$ \\
 & power-stage & chipalooza~\citep{src-power} & 4,696 & C/RC & on-resistance$^*$ \\
\midrule
Clock generation
 & phase-locked-loop & mssf-pll~\citep{src-pll} & 1,312 & C & lock jitter, power, period error$^*$ \\
 & rc-osc-500k & rc-osc-500k~\citep{src-rcosc} & 192 & C & energy per cycle, frequency error$^*$ \\
\midrule
I/O and drivers
 & gpio-output-predriver & sky130-fd-io~\citep{src-gpio} & 603 & C/RC & turn-on delay, drive droop, power, pull-up droop$^*$ \\
 & audio-dac-driver & iic-audiodac~\citep{src-audiodac} & 738 & C/RC & bridge on-resistance, delay, static imbalance$^*$ \\
\bottomrule
\end{tabular}}
\end{table}

\section{Physical Verification Rewards}
\label{app:physical-progress}
\subsection{DRC Reward and Controlled Layout Edits}
\label{app:drc-controls}
\paragraph{Rule locations.}
The sample space in \cref{eq:drc-credit} is
$\mathcal S_x=\bigsqcup_t\bigsqcup_{r\in\mathcal R_t}
\{(t,r,s):s\in S_{t,r}(x)\}$, where $\mathcal R_t$ is the deck of
tool $t$ and $S_{t,r}(x)$ its sites for rule $r$. One defect can
affect several sites in both tools. The fraction measures compliance
under these decks and has no calibrated interpretation as fabrication yield.

The submitted GDS undergoes the installed SKY130A KLayout back-end and grid
checks and Magic's full DRC. These checks determine the strict verdict.
For partial credit, a separate instrumented Magic pass enumerates rule
applications. We join contiguous collinear edge searches for the same
rule, plane and orientation, group area searches by connected shape,
and count distinct remaining local searches. A site fails once even if
it produces several error rectangles. The count uses the flattened
geometry to include repeated instances. When only the auxiliary pass
reports violations, we retain its checked-site count, log the discrepancy
and set its failed-site count to zero. Thus a clean hierarchical Magic
verdict and clean KLayout verdict give $D=1$. When only hierarchical
Magic finds violations, its error tiles enter as additional checked and
failed sites. KLayout counts the relevant edges for width, length and
spacing, shapes for area and enclosure, and vertices for grid and angle
checks. Each tool retains its own checks. Missing or inconsistent
verification evidence triggers review.

\paragraph{Sensitivity to added geometry.}
Suppose an edit adds $k$ passing checks and leaves every prior verdict
unchanged. For $N>0$ the increase is exactly
\begin{equation}
 D'-D=\frac{Bk}{N(N+k)}.
 \label{eq:padding}
\end{equation}
In the comparator with one narrow feature, adding 256 legal isolated
metal shapes increased $N$ from 241,643 to 248,811 while $B=3$ and
$L=1$ remained unchanged. Weighted physical credit rose from 0.199997517
to 0.199997589 (\cref{tab:physical-controls}). For any finite $k$ and
$B>0$, the layout still scores below $\alpha_{\rm phys}$ and cannot
enter electrical evaluation. Area uses the top-cell bounding box and
therefore does not penalize additions inside an unchanged boundary.

\begin{table}[ht]
\centering
\caption{Physical credit on four edits to the same comparator.
All preserve LVS and fail strict DRC. The last edit adds 256 isolated
metal shapes to the first. Scores are shown to nine decimal places.}
\label{tab:physical-controls}
\small
\setlength{\tabcolsep}{3pt}
\begin{tabular}{@{}lrrr@{}}
\toprule
Edit & $B$ & $N$ & $\alpha_{\rm phys}DL$ \\
\midrule
One narrow feature & 3 & 241,643 & 0.199997517 \\
Four narrow features & 12 & 241,727 & 0.199990071 \\
Sixteen narrow features & 48 & 242,063 & 0.199960341 \\
One narrow feature and fill & 3 & 248,811 & 0.199997589 \\
\bottomrule
\end{tabular}
\end{table}

\paragraph{Single repairs on GDS layouts.}
Starting from the clean OTA in \cref{fig:physical-checks}, we
independently omit the via and narrow a metal-2 segment on each
of the two inputs, output and bias. Each segment is $0.75\,\mu$m
long and narrows from $0.46$ to $0.11\,\mu$m. We regenerate the
GDS and run the physical verifier for all $2^8$ combinations.
Each of eight defects can be repaired in $2^7$ settings of the
others, giving 1,024 comparisons. Only the last repair in a
layout changes a strict physical failure to a pass.
Among the 225 layouts with both kinds of defect, restoring one
via or widening one segment can leave both checks failing.
Each of eight repairs has $(2^3-1)(2^4-1)=105$ such pairs.
The pairs share layouts and exhaust this edit set. The median
increase in $DL$ is 0.116 for a via and 0.00047 for a width repair.

Across all 256 layouts, each narrow segment contributes exactly
three failed rule locations. Even as the denominator changes,
$D$ always ranks a layout with fewer narrow segments higher.
For the 225 layouts failing both checks, the joint score also
orders layouts that differ at several sites. With
one, two, three or four missing vias, the ranges of $DL$ are
$[0.791,0.857]$, $[0.676,0.733]$, $[0.574,0.625]$ and
$[0.484,0.485]$, rounded to three decimals. They remain disjoint
across all 15 nonempty sets of width violations.

\paragraph{Gate reconnections on the 18 target graphs.}
For each netlist we enumerate MOS gate incidences in sorted device
bundle order, including multiplicities. We shuffle this list with
Python's \texttt{random.Random} using seeds 1 through 4. We take
the first four on distinct non-supply nets with at least one other
attachment, counting ports. We move each gate to its own
isolated net, keeping the device inventory fixed. Reversing the
edits gives three comparisons with opens on both sides
($4\to3$, $3\to2$, $2\to1$). The fourth repair restores the
target and is excluded. This graph test measures $L$ alone.
We recompute the correspondence after each edit and compare
unrounded scores. In 69 of 72 sequences, $L$ increases at all
three steps.

To test whether $L$ also orders faults at different locations,
we compare graphs from different sequences on the same circuit.
For each of six pairs of open counts we choose one of four
sequences for the smaller count and one of the other three for
the larger count. In 1,239 of $18\cdot6\cdot4\cdot3=1{,}296$
comparisons, the graph with fewer opens scores higher.
These comparisons reuse graphs. Each circuit contributes equally.

\paragraph{Component ablation.}
Let $b_D$ denote strict DRC success. The indicator $b_L$ requires
Netgen LVS, valid ports, exact inventory and a complete graph match.
Task-specific checks apply to both indicators. All rules give zero for
missing submissions, inconsistent resistor masks, unsupported geometry
and prohibited supply shorts. We multiply each score by 0.2.

\begin{table}[ht]
\centering\small
\caption{Physical scoring on model submissions and controlled OTA repairs.
The first three columns count groups whose score range exceeds the
threshold. The last three count repairs that raise the score, first
over all repairs and then in the subset where both layouts fail both
DRC and LVS. All thresholds apply after weighting.}
\label{tab:physical-components}
\newcommand{\PhysicalComponentRows}{%
Strict binary ($b_D b_L$) & 21 & 21 & 21 & 8 & 0 & 0 \\
Graded DRC ($D b_L$) & 28 & 28 & 28 & 96 & 0 & 0 \\
Graded LVS ($b_D L$) & 21 & 21 & 21 & 96 & 0 & 0 \\
Both graded ($DL$) & 29 & 27 & 26 & 1,024 & 840 & 420 \\
}

\begin{tabular}{@{}lrrrrrr@{}}
\toprule
& \multicolumn{3}{c}{72 attempt groups} & \multicolumn{1}{c}{1,024 repairs}
& \multicolumn{2}{c}{840 with both checks failing}\\
\cmidrule(lr){2-4}\cmidrule(lr){5-5}\cmidrule(l){6-7}
Physical score & $>0.005$ & $>0.01$ & $>0.02$ & $>0$ & $>0$ & $>0.01$ \\
\midrule
\PhysicalComponentRows
\bottomrule
\end{tabular}
\end{table}

\subsection{When Does Full Credit Certify LVS?}
\label{app:lvs-proof}

\paragraph{The comparison relation.}
We call two expanded circuits equivalent, written $G_r\simeq G_x$,
if there are bijections on devices and nets that preserve $\kappa$,
the entire multiset of terminal roles $\rho$ at each device--net pair,
and the attachment $\pi$ of each required port by name. Write
$\mathrm{LVS}_{\mathrm{exp}}=\ind{G_r\simeq G_x}$.
This fixes the equivalences allowed in the proposition. For example,
an interchangeable MOS source and drain share a role. Ordered capacitor
plates have distinct roles. The graph reader expresses dimensions in
micrometers to four decimal places. The claim concerns those normalized
keys. The graph contains every device terminal, including body and
supply connections, and every attached required port. Each vertex has
at least one such incidence. Repeating a port label adds no incidence.

\paragraph{Counting under a single correspondence.}
Let $A_i$ be the multiset of incidences in graph $G_i$. Each occurrence
of a role $t\in\rho(v,w)$ contributes $(v,w,t)$. Each attached port
$p$ contributes $(p,\pi(p),\mathrm{port})$. Port and device identifiers
are disjoint. A source and body tied to the same net contribute twice.
Let $\phi=(\sigma,\tau)$ be partial injections on devices and nets,
respectively. Device pairs must agree in type. Port names are fixed.
The search respects unambiguous port anchors. All roles on a device
use the same $\sigma$ and all incidences on a net use the same $\tau$.

On a paired net $w$, intersect the mapped target incidences with those
of $\tau(w)$ as multisets, counting only mapped endpoints. Denote the
intersection by $B_w$. A pair has support ($s_w=1$) if $B_w$ touches
two devices, touches a device and a named port, or exhausts both nets.
Otherwise $s_w=0$. This gives credit for a correctly isolated port,
such as a spare PLL pin. A loose terminal alone cannot earn credit
against a larger net. With $T_i=|A_i|$, define
\begin{equation}
 \mathrm{TP}_\phi=\sum_{w\in\operatorname{dom}\tau}s_w |B_w|,
 \qquad \mathrm{FP}_\phi=T_x-\mathrm{TP}_\phi,
 \qquad \mathrm{FN}_\phi=T_r-\mathrm{TP}_\phi .
 \label{eq:matched-union}
\end{equation}
Injectivity makes all three counts nonnegative. Every unsupported
incidence remains unmatched. The verifier stores $M=\mathrm{TP}_\phi$
and $U=T_r+T_x-M$. Substitution gives
$U=\mathrm{TP}_\phi+\mathrm{FP}_\phi+\mathrm{FN}_\phi$ exactly for
every pairing, including a partial one. The two score expressions
therefore agree on every submission for which the graph score is defined.

\begin{proposition}[Full credit and expanded-circuit LVS]
\label{prop:lvs}
For a nonempty target, write $L(\phi)$ for \cref{eq:physical-progress}
at pairing $\phi$ and $L^\star=\max_\phi L(\phi)$ over admissible
pairings. Then
\begin{equation}
 0\le L(\widehat\phi)\le L^\star\le 1,\qquad
 \ind{L(\widehat\phi)=1}\le\ind{L^\star=1}=\mathrm{LVS}_{\mathrm{exp}}.
 \label{eq:lvs-equivalence}
\end{equation}
If canonicalization finishes on isomorphic inputs with corresponding
initial colors, the first two indicators are also equal.
\end{proposition}
\noindent\textit{Proof.}
Both factors lie in $[0,1]$. Let $I$ and $V_\cup$ be the inventory
intersection and union sizes. Since $V_\cup,U>0$,
\begin{equation}
 1-L(\phi)=\frac{V_\cup-I}{V_\cup}
       +\frac{I}{V_\cup}\frac{\mathrm{FP}_\phi+\mathrm{FN}_\phi}{U}.
 \label{eq:graph-deficit}
\end{equation}
If $L(\phi)=1$, both nonnegative deficits vanish. Thus $I=V_\cup$
and $\mathrm{FP}_\phi=\mathrm{FN}_\phi=0$. Every incidence on each
side has exactly one partner under the same $\phi$. Every device and
net occurs in an incidence, so the two partial injections are total
and onto. They preserve types, roles with multiplicity, and port names.
They witness $G_r\simeq G_x$.

Conversely, take the bijections witnessing $G_r\simeq G_x$. They
respect every port anchor and give equal inventories. Each paired
intersection exhausts both nets, so even a singleton satisfies the
support rule. Hence $\mathrm{FP}_\phi=\mathrm{FN}_\phi=0$ and
$L(\phi)=1$. The finite maximum attains one. The first direction
applies to every verified pairing. We prove the implementation claim below.

\par\smallskip\noindent\textit{Implementation.}
Netgen exports the hierarchy before device reduction. We group
identical devices with the same role attachments and keep their
multiplicities. The canonical ordering refines net colors using
incident roles and typed device bundles. It fixes singleton colors,
orders residual components by their encodings, and resolves a remaining
ambiguous class by trying each pivot and keeping the least encoding.
Assume the initial colors agree under the isomorphism, including the
supply, ground and body markings, and that canonicalization finishes.
Then refinements correspond round by round. Isomorphic components
have the same boundary colors and pivot choices correspond bijectively.
Induction on the recursion gives the same sorted encoding, even when
several orders tie. The verifier tests the identity pairing in this
order and recounts the unreduced incidences with multiplicities.
Thus on this domain $L^\star=1$ implies $L(\widehat\phi)=1$.\hfill$\square$

\paragraph{Search coverage.}
We checked completion on all 18 target graphs. Eight permutations of
net identifiers and device order per target preserved full credit in
all 144 trials. We also re-extracted the graphs of all 16 submitted
layouts with $0<L<1$. For each graph we randomly renumbered nets and
shuffled device bundles eight times. All 128 permutations preserved
the matched and union counts for both devices and incidences.

For any isomorphic input preserving the initial colors,
the complete recursion has the same depth and total work under the
implementation's deterministic budget, which counts vertices and
bundles visited. Outside this domain a cutoff can leave vertices
unresolved. When the encodings differ, the verifier seeds pairings
from Netgen partitions, named ports and canonical order, then alternates
device and net assignments for up to six rounds per initialization.
It retains the best verified pairing and counts unresolved incidences
in the denominator. A score of one always supplies a witness. The
search can underestimate the maximum partial overlap.

\paragraph{Why include the inventory?}
With all terminals covered, type preservation already implies equal
inventories. The inventory factor changes partial credit. For example,
duplicating a 3\,V comparator halves this factor and gives
$L=\tfrac12(480/953)$. Moving one amplifier body terminal from the
analog supply to the digital supply leaves the inventory intact and
gives $(\mathrm{TP},\mathrm{FP},\mathrm{FN})=(3736,1,1)$, hence
$L=3736/3738$. The verifier checks the integer counts before rounding.

\paragraph{A counterexample for Netgen with parallel reduction.}
The independent Netgen check uses zero explicit width and length
tolerances and retains the SKY130A
\href{https://github.com/fossi-foundation/open-pdks/blob/c6d73a35f524070e85faff4a6a9eef49553ebc2b/sky130/netgen/sky130_setup.tcl}{parallel width rule}.
In a netlist control, take two inverters with distinct named inputs and outputs, shared
supplies, and all lengths $0.15\,\mu$m. Keep the nMOS widths fixed at
$0.50$ and $0.85\,\mu$m. Exchange the two parallel pMOS pairs
(widths in $\mu$m) between the inverters,
\[
  \bigl((1,3),(2,2)\bigr)\longmapsto\bigl((2,2),(1,3)\bigr).
\]
Each branch retains total width four. The global multiset of individual
widths also agrees. We ran both checks. Netgen accepted the pair and
the inventory matched. The fixed port names prevent exchanging the
branches. The six ports, eight nMOS terminals and eight pMOS source
and body terminals match. All eight pMOS gate and drain attachments
change, giving
\[
 (\mathrm{TP},\mathrm{FP},\mathrm{FN})=(22,8,8),\qquad
 L=\frac{22}{38}=\frac{11}{19}<1.
\]
Reordering devices and exchanging allowed source and drain roles alone
gave $L=1$. Thus even Netgen acceptance together with inventory equality
can admit circuits that differ under expanded-circuit LVS. The physical
gate also checks the actual port geometry and design rules, which lie
outside the graph proposition.

In a separate 12-bit SAR control, exchanging capacitor lengths
$6.30$ and $6.35\,\mu$m at width $6.30\,\mu$m preserves the inventory.
Netgen flags the length mismatch at zero explicit tolerance. All 18
reference layouts pass this check.

\section{Functional and Performance Reward Aggregation}
\label{app:aggregation-details}
\paragraph{Measurement domains and aggregation.}
The 18 tasks have 69 axes, including 18 bounding-box areas. The
bounding box includes hierarchy, all layers and label origins.
Of the 51 electrical axes, 46 favor smaller values and five favor
larger ones. We take the magnitude of GPIO drive droop before applying
\cref{eq:ratio}. The remaining readings enter in their declared units.
The task fixes whether an axis admits zero. Of the electrical axes,
27 require a strictly positive value and 24 admit zero.
A nonpositive or invalid reference invalidates the measurement.
A missing, nonfinite or out-of-domain candidate value gives $Q=0$.
An admissible zero error contributes zero cost. If only area improves and the footprint halves,
then $Q=1/(1-p_{\rm area}/2)$. For a task with $p_{\rm area}=0.2$
this gives $Q=10/9$ and $R=19/18$.

The 18 tasks specify 32,302 functional conditions in total.
The first four draws and the clean control account for 26,542 conditions.
The four additional draws contribute 5,760. One simulation can supply
several conditions.
The average includes all conditions declared for a task. Each condition
groups checks by test family, case, local draw and spatial field.
Repeated predicates with the same key count once and must all pass.
If the layout in the example following \cref{eq:condition-credit} passes
strict physical verification, its reward is $R=0.2+0.3F=0.4625$.
A failed verifier or unusable reference is an evaluation error.

\paragraph{Local tradeoffs and sensitivity to weights.}
For positive costs, let $\mathbb E_p$ denote the average over axes
with weights $p_d$. Expanding $\log Q=-\log\mathbb E_p[z]$ around
parity ($\log z_d=0$ for every axis) gives
\begin{align}
 \log Q
 &=-\mathbb E_p[\log z] - \tfrac12\operatorname{Var}_p(\log z)
   +O(\|\log\mathbf z\|_\infty^3).
 \label{eq:dispersion}
\end{align}
This follows by expanding $z_d=\exp(\log z_d)$ to second order and
substituting the weighted mean into the logarithm.
Thus near parity the weighted geometric and harmonic means have
the same first-order response. At fixed mean log cost, dispersion
reduces log harmonic quality to second order. We evaluate the exact
expression in \cref{eq:harmonic} at every score. These statements
concern the aggregation of relative costs. A physical change within a
numerical tolerance band can leave a cost unchanged.

\paragraph{Weight transfer for the PLL.}
For a qualified layout with relative costs $\mathbf z$ and normalized
weights $\mathbf p$, beating the reference requires
$\mathbf p^\top\mathbf z<1$. The smallest transfer of weight that
eliminates the advantage is
\begin{equation}
 \rho=\min_{\mathbf q\ge 0,\ \sum_d q_d=1,\ \mathbf q^\top\mathbf z\ge 1}
 \tfrac12\|\mathbf q-\mathbf p\|_1 .
 \label{eq:preference-margin}
\end{equation}
Half the $\ell_1$ distance counts the weight moved only once.
If no such weights exist, set $\rho=\infty$. For the PLL in
\cref{sec:reference-win}, the relative costs for jitter, period error,
power and area are 0.73536, 0.74599, 0.98232 and 1.48359.
The corresponding weights are 0.4, 0.2, 0.2 and 0.2. Moving weight
from jitter to area has the largest effect per unit transferred,
since these axes have the smallest and largest costs. Jitter carries
enough weight to reach parity in one transfer. With unrounded costs,
$\rho=(1-\mathbf p^\top\mathbf z)/(z_{\rm area}-z_{\rm jitter})
\simeq 0.08483$.

\section{Verifier Implementation and Validation}
\label{app:exploits}

\subsection{Physical Verification Controls}
\label{sec:validation}
Three interrupted routes in the comparator passed DRC and preserved
the device inventory but lost wiring credit. Conversely, adding one,
four or sixteen narrow metal features preserved LVS but failed 3, 12
or 48 checks (\cref{tab:physical-controls}). All six layouts
scored below 0.2 and stopped before simulation.

\subsection{Faithful Extraction}
\label{sec:extraction}
The verifier extracts the flattened layout with Magic in up to three passes, including
capacitance with net-to-net coupling, the same under stable node names, and,
for RC tasks, wire resistance, whose node capacitances are reattached and
checked against the capacitance-only pass~\citep{magic}.
The capacitance audit contracts wire resistors for accounting and
checks pairwise couplings and total capacitance at each node. The
absolute tolerance is $0.1$ fF plus the contribution of native entries
below the $1$ aF export resolution to the term being checked.
The verifier uses Magic patches for RC unit conversion and port
short handling and a Netgen patch for order-dependent property
comparisons (\cref{tab:upstream-tool-fixes}).
A lossless canonical rewrite orders the extracted netlist. The
verifier applies a star--mesh transform to isolated capacitive
conductors. For clusters exceeding the mesh budget, it retains the
capacitors and adds a $1$ T$\Omega$ path to the substrate per
resistively connected component.

For duplicate port labels, the verifier first prefers conductor layers.
It then orders by the label rectangle center's $x$ and $y$ coordinates,
layer rank, and file order. The retained label must attach to compatible
paint in the native geometry. A port omitted by the exporter binds to a
unique representative only when native extraction identifies the same
electrical net. The verifier preserves the conductor's wire resistance.

\paragraph{Numerical resolution.}
In the SAR ADC, the output code has one-LSB resolution. Sweeping the
input around a fixed decision boundary resolves the sub-LSB shifts
in \cref{fig:sar}. The candidate and reference use the same readout.

\begin{table}[t]
\centering\small
\caption{Bug fixes we contributed to Magic and Netgen that were
incorporated upstream.}
\label{tab:upstream-tool-fixes}
\begin{tabular*}{\linewidth}{@{\extracolsep{\fill}}lp{.59\linewidth}ll@{}}
\toprule
Tool & Fix & Pull request & Upstream commit \\
\midrule
Magic & Honor the R/C units declared in \texttt{.ext} files when building distributed resistance networks.
 & \href{https://github.com/RTimothyEdwards/magic/pull/578}{\#578}
 & \href{https://github.com/RTimothyEdwards/magic/commit/4205ad22bf919cc183af997b60c21140fd6d6fa9}{\texttt{4205ad2}} \\
Magic & Guard the extraction mask lookup for unknown layer names.
 & \href{https://github.com/RTimothyEdwards/magic/pull/579}{\#579}
 & \href{https://github.com/RTimothyEdwards/magic/commit/20f804e34a452ed3eb59f0e7c26e7f9ad1881973}{\texttt{20f804e}} \\
Magic & Size resistance-extraction buffers to preserve full node names and prevent overflow.
 & \href{https://github.com/RTimothyEdwards/magic/pull/580}{\#580}
 & \href{https://github.com/RTimothyEdwards/magic/commit/2826fba35d28e63c7d009261aa1a7e07b80f278a}{\texttt{2826fba}} \\
Magic & Use resistor body layers to distinguish devices sharing a model name.
 & \href{https://github.com/RTimothyEdwards/magic/pull/584}{\#584}
 & \href{https://github.com/RTimothyEdwards/magic/commit/c03c7d555df02673213fb2e4245d6d3f4fea2b09}{\texttt{c03c7d5}} \\
Magic & Prevent overlap-area overflow in coupling-capacitance extraction.
 & \href{https://github.com/RTimothyEdwards/magic/pull/585}{\#585}
 & \href{https://github.com/RTimothyEdwards/magic/commit/3a42123008629b3920f4c50dd77e181875bcb826}{\texttt{3a42123}} \\
Magic & Prevent ideal port shorts from bypassing extracted wire resistance.
 & \href{https://github.com/RTimothyEdwards/magic/pull/589}{\#589}
 & \href{https://github.com/RTimothyEdwards/magic/commit/04b5fe27813014582e0ede380b802cd4df489c0e}{\texttt{04b5fe2}} \\
Magic & Clip overlap to actual split-tile geometry and preserve diagonal port connections.
 & \href{https://github.com/RTimothyEdwards/magic/pull/590}{\#590}
 & \href{https://github.com/RTimothyEdwards/magic/commit/26de026908df9f4b646afc0f7ae66cf2bac3f238}{\texttt{26de026}} \\
Netgen & Preserve per-instance dimensions and explicit properties when deriving area and perimeter.
 & \href{https://github.com/RTimothyEdwards/netgen/pull/116}{\#116}
 & \href{https://github.com/RTimothyEdwards/netgen/commit/287d6eacc24acedbea952077198e467eb3799b84}{\texttt{287d6ea}} \\
Netgen & Keep Tcl option tables at stable addresses to prevent cached indices selecting the wrong option.
 & \href{https://github.com/RTimothyEdwards/netgen/pull/117}{\#117}
 & \href{https://github.com/RTimothyEdwards/netgen/commit/265ee244b91cc255a265d45a52e1fbe6f99403c0}{\texttt{265ee24}} \\
Netgen & Match interchangeable device records before series or parallel reduction to avoid order-dependent LVS errors.
 & \href{https://github.com/RTimothyEdwards/netgen/pull/120}{\#120}
 & \href{https://github.com/RTimothyEdwards/netgen/commit/c282d82a6128696c21e5f473ea2d87abd6cb2d4d}{\texttt{c282d82}} \\
\bottomrule
\end{tabular*}
\par\smallskip
Companion regression tests were incorporated upstream
(Magic \href{https://github.com/RTimothyEdwards/magic_regression_tests/pull/2}{\#2},
\href{https://github.com/RTimothyEdwards/magic_regression_tests/pull/3}{\#3}, and
\href{https://github.com/RTimothyEdwards/magic_regression_tests/pull/4}{\#4},
and Netgen \href{https://github.com/RTimothyEdwards/netgen_regression_tests/pull/1}{\#1},
\href{https://github.com/RTimothyEdwards/netgen_regression_tests/pull/2}{\#2}, and
\href{https://github.com/RTimothyEdwards/netgen_regression_tests/pull/3}{\#3}).
\end{table}

\section{Measuring Spatial Matching on the Extracted Layout}
\label{app:matching}

\paragraph{The distance term.}
For two MOS devices of width $W$
and length $L$ separated by $\ell_{ij}$, \citet[Eq.~(5)]{pelgrom1989}
model the variance of the difference in a device parameter $P$ as
\begin{equation}
  \operatorname{Var}(P_i-P_j)
  = \frac{A_P^2}{WL} + S_P^2\,\ell_{ij}^2 .
  \label{eq:pelgrom}
\end{equation}
At fixed device area, placement can still change the second term.
The area-dependent term describes local random mismatch.
The SKY130 mismatch models supply local random offsets.
Following \citet{linares2007tcad}, we use the linear fields in
\cref{eq:related-gradient} to probe the distance term.
The four directions $\Theta=\{0^\circ,45^\circ,90^\circ,135^\circ\}$
satisfy $\sum_{\theta\in\Theta}\mathbf u_\theta\mathbf u_\theta^\top=2I$.
Thus the mean squared perturbation difference for a pair in one class obeys
\begin{equation}
 \frac14\sum_{\theta\in\Theta}
 \bigl(d_i(\theta)-d_j(\theta)\bigr)^2
 =\frac{G_c^2}{2}\ell_{ij}^2.
 \label{eq:four-direction-distance}
\end{equation}
This identity concerns the applied field. We use the field strengths
below as reproducible stress levels without fitting them to SKY130.

\paragraph{From device position to differential error.}
Consider two branches $A$ and $B$, each made of two identical, equally
weighted units on a line with sites $0,h,2h,3h$. Write $\mu_A,\mu_B$ for
the mean positions of their units. In a linear parameter field of slope $G$
along that line, the difference of the branches' mean perturbations is
\[
  \overline d_A-\overline d_B=G(\mu_A-\mu_B).
\]
With order $AABB$, the respective mean positions are $h/2$ and $5h/2$,
giving an absolute difference of $2|G|h$. With order $ABBA$, both means
are $3h/2$ and the difference vanishes. This calculation explains how placement
can affect matching with no change to the netlist. Equal centroids cancel
this linear component under the stated equal-weight assumption. Actual
outputs also depend on bias, device weights, diffusion geometry and routing,
so the verifier runs the circuit simulation for each field.

\paragraph{Choice of field strength.}
\citet[Table~I, p.~1437]{pelgrom1989} report a threshold distance
coefficient $S_{V_T}=4\,\mu\mathrm{V}/\mu\mathrm{m}$ for both nMOS and
pMOS in a $2.5\,\mu\mathrm{m}$ process. We use that magnitude to set
a reproducible stress level across tasks. The coefficient in their
variance model and the fixed amplitude in our test have different
interpretations. For gates $100\,\mu\mathrm{m}$ apart, our field can
produce at most $0.4$\,mV of threshold difference. By
\cref{eq:four-direction-distance}, the root mean square over the four
directions is $0.283$\,mV. A random plane with independent, zero-mean
slopes on the two coordinate axes would match this second moment at
$S_{V_T}=G_c/\sqrt{2}\simeq 2.83\,\mu\mathrm{V}/\mu\mathrm{m}$.
This identity concerns the pairwise input perturbation. The nonlinear
output and its worst case need separate simulation.

For poly resistors and MIM capacitors, our $100$~ppm/$\mu$m gradient
gives $|d_i-d_j|=0.01$ over $100\,\mu\mathrm{m}$ along the field.
For comparison,
\citet[Example~2.2, p.~71]{maloberti2001passives} uses a
$200$~ppm/$\mu$m resistivity gradient for poly resistors.
In the capacitor model of \citet[Eqs.~(3)--(4), Sec.~VI]{lin2012capacitors},
$C\propto 1/t$ for oxide thickness $t$. At $t_0=40$~nm, their thickness
gradient $\gamma=10$~ppm gives $|\nabla C|/C=\gamma/t_0=250$~ppm/$\mu$m
to first order.

\paragraph{What the simulator changes.}
The positions in \cref{eq:related-gradient} are the area centroids of individual
MOS gates, poly-resistor bodies or MIM top plates. The class origin is the
arithmetic mean of those positions. The verifier changes the MOS threshold
offset, scales the modeled poly resistance or scales the MIM device
multiplier. Extracted wire parasitics are held fixed within a layout's field
comparison. Centering makes an overall translation cancel in the prescribed
parameter perturbations. Independent re-extraction under translation tests
the numerical behavior of the whole measurement.

\begin{table}[t]
\centering\small
\caption{Coverage of the leaderboard verifier. $N$ counts distinct mismatch
settings, including the control without mismatch. $C_f$ counts functional conditions
for that control and the first four draws. $C_n$ counts conditions added
by the four draws at the nominal operating point. Each row has one metric evaluated over both
sets. We maximize the measured error or cost to obtain the worst case
and minimize rejection. $w$ gives the weight before normalization.}
\label{tab:field-readouts}
\setlength{\tabcolsep}{3pt}
\begin{tabular}{@{}p{.21\linewidth}rrr p{.48\linewidth}r@{}}
\toprule
Circuit & $N$ & $C_f$ & $C_n$ & Physical quantity & $w$\\
\midrule
Current DAC & 17 & 1,512 & 336 & Absolute endpoint-fit INL at the 38 interior codes per curve (LSB). & 1.5\\
Resistor DAC & 17 & 1,323 & 312 & Absolute INL at 14 interior codes using endpoints 1 and 208 (LSB). & 0.5\\
12-bit SAR ADC & 17 & 702 & 368 & Absolute error of the boundary midpoint relative to $4096 V_\mathrm{in}/(3.3\,\mathrm V)$ (LSB). & 1.5\\
3 V comparator & 17 & 153 & 88 & Absolute input offset (V). & 1.5\\
High-bandwidth op-amp & 17 & 144 & 32 & Absolute differential input at the 1.65\,V output crossing (V). & 0.5\\
Bias generator & 25 & 208 & 96 & Absolute fractional error from the specified multiples of 50\,nA. & 1\\
Power-on reset & 25 & 169 & 60 & Distance of each trip voltage from its allowed interval midpoint, divided by the half-width. & 0.5\\
Time-to-digital converter & 17 & 72 & 16 & Absolute INL across eight thresholds (LSB). & 0.5\\
Wavelet filter & 25 & 377 & 108 & Low-pass amplitude ratio at 1\,kHz versus 4\,kHz. & 0.5\\
SC converter & 25 & 273 & 60 & Absolute deviation of loaded output from half the 1.8\,V supply (V). & 0.5\\
Power stage & 17 & 108 & 32 & Port-to-port on-resistance at a 100\,mV drop (m$\Omega$). & 1.5\\
PLL & 33 & 354 & 112 & Absolute fractional period error across 113 lock tests. & 0.5\\
RC oscillator & 33 & 170 & 32 & Absolute fractional frequency error from 500\,kHz. & 0.5\\
GPIO predriver & 25 & 1,703 & 324 & Absolute voltage change under the specified pull-up control load (V). & 0.5\\
Audio DAC driver & 17 & 153 & 32 & Absolute static imbalance (ppm). & 1\\
Bandgap reference & 41 & 17,829 & 3,460 & Absolute deviation from 1.20\,V in temperature, supply and startup tests (V). & 0.5\\
Low-dropout regulator & 41 & 525 & 160 & Absolute deviation from 1.8\,V in loaded and no-load measurements (V). & 0.5\\
Sample-and-hold & 25 & 767 & 132 & Absolute DC tracking error across six input levels (V). & 0.5\\
\bottomrule
\end{tabular}
\end{table}

\paragraph{Sampling design.}
We use seeds 2001 through 2008. We order devices by model and physical
position separately in each layout. Within a layout, each device
receives the same local offset with the field on and off.
Let $s_{j,k}$ denote the local draw under coverage
$j\in\{f,n\}$ and direction $k$. The set $G_k$ contains the nonzero fields assigned
to that direction. For metric $d$, the protocol specifies operating
points $P_d(s,g)$ for each local draw $s$ and field $g$. Both layouts
use the same points. With $\varnothing$ denoting zero local offsets, define
\begin{equation}
\begin{aligned}
 \mathcal S &=
 \{(\varnothing,0)\}
 \cup\bigcup_{j,k}\left(\{s_{j,k}\}\times(\{0\}\cup G_k)\right),\\
 \Omega_d &= \{(p,s,g)\mid(s,g)\in\mathcal S,\ p\in P_d(s,g)\}.
\end{aligned}
\end{equation}
For example, a five-corner
sweep has $5\times4+1\times4=24$ local-only cases. Nominal tests
retain intrinsic sweeps, such as temperature for reference accuracy
or input codes for linearity. Each declared functional
condition has equal weight. The four additional draws give nominal
operation more weight in that average. Other performance axes retain
their specified operating points. Fields for different device classes
run separately. The bandgap,
regulator and sample-and-hold test both field signs. A layout's worst
case may occur without a field. Where a specification gives a range,
choosing its midpoint as a target is an engineering preference. For the
reset circuit, the normalized error is zero at the midpoint and one at
either limit. Functional credit uses the specified interval.

\paragraph{PLL coverage in \cref{tab:field-readouts}.}
The control without mismatch tests nine lock points. The first
four local draws test five each with the field off and three for
each of three fields. Each setting also includes 16 open-loop
conditions and one stress check. This gives
$C_f=26+4\cdot22+12\cdot20=354$. The four additional draws use
three open-loop conditions, three lock points and one stress check
per setting, so $C_n=16\cdot7=112$. The period metric covers
$9+4\cdot5+28\cdot3=113$ lock tests. Each field test has a
zero-field counterpart at the same operating point and local draw.

\begin{table}[ht]
\centering\small
\caption{Functional passes under three nested evaluations on the same
12 attempts per circuit. The w/o mismatch setting uses zero perturbations.
Local covers eight draws with the field off. The final column
adds the spatial fields paired with those draws. Physically rejected
attempts fail all three evaluations.}
\label{tab:gradient-passes}
\newcommand{\GradientPassRows}{%
\texttt{audio-dac-driver} & 9 & 4 & 4 & 4\\
\texttt{bandgap-reference} & 7 & 7 & 2 & 2\\
\texttt{bias-generator} & 5 & 2 & 0 & 0\\
\texttt{comparator-3v} & 12 & 10 & 0 & 0\\
\texttt{current-dac-8bit} & 10 & 4 & 2 & 2\\
\texttt{gpio-output-predriver} & 8 & 3 & 3 & 3\\
\texttt{low-dropout-regulator} & 5 & 4 & 0 & 0\\
\texttt{opamp-high-gbw} & 5 & 3 & 2 & 2\\
\texttt{phase-locked-loop} & 6 & 3 & 1 & 1\\
\texttt{power-on-reset} & 4 & 4 & 4 & 3\\
\texttt{power-stage} & 8 & 5 & 5 & 5\\
\texttt{rc-osc-500k} & 6 & 6 & 0 & 0\\
\texttt{resistor-dac-8bit} & 3 & 2 & 1 & 0\\
\texttt{sample-hold} & 5 & 4 & 3 & 3\\
\texttt{sar-adc-12bit} & 6 & 3 & 3 & 3\\
\texttt{sc-wavelet-filter} & 8 & 1 & 0 & 0\\
\texttt{switched-cap-2to1-converter} & 7 & 6 & 5 & 5\\
\texttt{tdc} & 11 & 6 & 6 & 6\\
\midrule Total & 125 & 77 & 41 & 39\\
}

\begin{tabular}{@{}lrrrr@{}}
\toprule
Circuit & Physical pass & w/o mismatch & Local & Local + gradient\\
\midrule
\GradientPassRows
\bottomrule
\end{tabular}
\end{table}

\paragraph{How a gradient affects a passing layout.}
For each of the 39 full passes we recompute the candidate and reference
worst cases separately. A nonzero gradient gives the worst reading
for 19 candidates, counting changes of any magnitude. In Astra's second
time-to-digital converter, the reference INL stays at 0.05384~LSB
to five decimal places. The candidate's worst INL rises by 11.7\%.
After applying the tolerance in \cref{eq:ratio}, its relative cost
rises from 1.169 to 1.307 and $Q$ falls from 0.937 to 0.914.
The SAR illustration in \cref{fig:sar} fixes the code and sets local
offsets to zero. The scored test measures code boundaries.

\paragraph{Sensitivity to individual draws and circuits.}
Of 38 layouts that first fail under mismatch, 27 fail on at
least two distinct local draws, counting each draw and its
associated fields together. Omitting one draw at a time in seed
order gives 41, 41, 40, 41, 39, 41, 39 and 41 passes out of 77.
We also keep all draws and remove one circuit at a time.
Across the 18 omissions, the share of nominal passes that fail
under mismatch ranges from $28/67$ (41.8\%, excluding the
comparator) to $38/71$ (53.5\%, excluding the time-to-digital
converter).

\paragraph{Why test both signs?}
Reversing a gradient can either reinforce or offset an existing
local mismatch. On the bandgap reference, regulator and sample-and-hold,
we compare opposite fields while fixing the layout, device class,
local draw, angle and operating point. Among 59,952 pairs across 17
layouts, 1,239 condition verdicts change with the sign. Of the
conditions passing with the field off, 135
fail only for the positive sign and 408 only for the negative sign.
The same five layouts pass the complete suite under either sign.

\paragraph{What four directions can resolve.}
Suppose a scalar readout $y$ is differentiable in the device perturbations
at zero field for one fixed local realization. Write $s_i=\partial y/\partial d_i$ at that point. For a
single class, the first-order directional response and its sensitivity vector are
\[
 \Delta y_{\rm lin}(\theta)=G_c\,\mathbf u_\theta^\top\mathbf v,
 \qquad \mathbf v=\sum_{i\in c}s_i(\mathbf x_i-\bar{\mathbf x}_c).
\]
Thus equal geometric centroids alone need not minimize a circuit's response
when the sensitivities differ. The continuous worst magnitude is
$M=|G_c|\,\|\mathbf v\|_2$. Modulo reversal, one of the four directions
lies within $\pi/8$ of $\mathbf v$ whenever $M>0$. Their sampled maximum
$M_4$ therefore satisfies
\[
 M\cos(\pi/8)\le M_4\le M .
\]
For this linear scalar model the largest possible underestimate is 7.61\%
of $M$, attained halfway between adjacent directions. This bound also holds
for a maximum over several such scalar readouts by applying it at the
maximizer. This bounds the magnitude of the increment. A nonzero
baseline can make only one sign cross a specification limit even for
a linear response. The bound requires the same sensitivity
vector in all four directions. It need not hold for our sampled worst case,
which changes the local draw with direction.

\paragraph{Scope of inference.}
The wavelet filter's fixed-seed time-domain charge-noise test evaluates a
different physical observable. Global process corners and the applied
fields supplement nominal extraction. The fixed draws and field strengths
define repeatable stress cases. Manufacturing yield requires a calibrated
variation model and additional sampling.

\noindent\begin{minipage}{\textwidth}
\section{Comparison with Other Layout Benchmarks}
\label{app:concurrent}
\captionof{table}{Layout evaluation across benchmarks. The IC-Atlas column covers
its analog tasks. Device counts include multiplicities and fingers.
Crosses mark features absent from scoring submitted layouts.}
\label{tab:concurrent}
\centering
\small
\setlength{\tabcolsep}{4pt}
\renewcommand{\arraystretch}{1.18}
\begin{tabular}{@{}p{0.14\textwidth}p{0.185\textwidth}p{0.18\textwidth}p{0.19\textwidth}p{0.21\textwidth}@{}}
\toprule
 & ICLayout-Bench \citep{iclayoutbench} & AnalogLayoutWorld \citep{analoglayoutworld} & IC-Atlas \citep{icatlas} & \bench{} \\
\midrule
Agent input & Fixed netlist & Fixed netlist & Specifications, free topology and sizing & Fixed netlist \\
Tasks & 165 (92 public), 13 processes & 40, sky130 & 9 analog, sky130 & \ReleaseTaskCount{}, sky130 \\
Devices per task & Median 33, only 4 public cases $\geq$1,000 & Not reported & Chosen by agent & \MinimumDeviceCount{}--\MaximumDeviceCount{} sized devices, median \MedianDeviceCount{} \\
Reference & Declared targets or pre-layout values & Area targets and expert rules & Task baseline & Reference layout measured with the task verifier \\
Scoring & Gated weighted product & Weighted sum including placement rules & Qualified quality and optimization trajectory & Partial physical and functional credit, then weighted harmonic mean \\
Local random mismatch & $\times$ & $\times$ & $\times$ & Per-device random perturbations \\
Spatial gradients & $\times$ & $\times$ & $\times$ & Applied across device coordinates \\
Geometry-derived SA/SB & $\times$ & $\times$ & $\times$ & Measured per MOS finger \\
\bottomrule
\end{tabular}

\smallskip
\begin{minipage}{0.98\textwidth}
\footnotesize
We checked all 92 public ICLayout-Bench tasks and all 40 AnalogLayoutWorld tasks.
Nine AnalogLayoutWorld tasks reserve mismatch or Monte Carlo analyses for
source-netlist qualification. The bandgap task scores five post-layout analyses
and uses 30 random seeds only on the source. Some input netlists in both
benchmarks set \texttt{sa=0} and \texttt{sb=0}
(\href{https://huggingface.co/datasets/lizhangmai/ICLayout-Bench/tree/f4eaa1dbae749edfa234721822cfa184ec029f78/tasks}{ICLayout-Bench tasks},
\href{https://github.com/Nova-Silicon/AnalogLayoutWorld/blob/312c3a02635de9b8c74eac00f784a164c1ddbe0b/src/eda/postsim.py}{AnalogLayoutWorld scorer},
\href{https://github.com/Nova-Silicon/AnalogLayoutWorld/blob/312c3a02635de9b8c74eac00f784a164c1ddbe0b/tasks/sky130-adb-bandgap-reference-pvt-layout/tests/task/testbench/measurement.json}{bandgap configuration}).\par
IC-Atlas uses parasitic extraction and operating-condition sweeps. Its nine
analog tasks omit local random mismatch, spatial gradients, and geometry-derived SA/SB.
In \bench{}, SA/SB enter even at zero gradient (\cref{sec:lde}).
\end{minipage}
\end{minipage}

\subsection{Scoring Rules for Submitted Layouts}
\label{app:scoring-comparison}
ICLayout-Bench~\citep[Eq.~(1)]{iclayoutbench} scores a layout by
\[
 S_{\mathrm{IC}}=100\,G\prod_j c_j^{w_j},\qquad \sum_j w_j=1 .
\]
Here $G$ is one if all required physical and functional checks pass
and zero otherwise. The $c_j\in[0,1]$ measure area and electrical
performance. Each electrical metric takes its lowest normalized credit
across required conditions. A single DRC or LVS failure gives zero
overall.

AnalogLayoutWorld~\citep[Eqs.~(1)--(3), App.~C]{analoglayoutworld}
assigns partial credit at several stages. With its published weights,
\[
 \begin{aligned}
 S_t &= 0.10 I_G + I_L(0.10+0.10 I_D)\\
     &\quad + E_t(0.20 C_t+0.10 Q_t+0.40 F_t),\\
 E_t &= I_G I_L I_{\mathrm{GEO}} I_M .
 \end{aligned}
\]
The indicators record GDS submission ($I_G$), LVS and DRC passes
($I_L,I_D$), and geometric and morphology checks
($I_{\mathrm{GEO}},I_M$). Compactness $C_t=\min(1,\rho_t/\rho_t^\star)^2$
compares the effective device-area fraction $\rho_t$ with its target.
$Q_t$ scores matching, routing and power delivery. $F_t$ is the
fraction of required electrical tests verified to pass after extraction.
A submitted GDS that fails LVS earns only 0.10. With LVS passing, a
layout that fails DRC can still earn up to 0.90. Analog Design Bench
also gives partial credit for electrical tests~\citep{longhorizonanalog}.

Both benchmarks use binary DRC and LVS outcomes. In \bench{}, the
physical reward $0.2DL$ credits the fraction $D$ of checked locations
that satisfy their rules and the agreement $L$ in device inventory and
terminal and port connections (\cref{eq:drc-credit,eq:physical-progress}).

As in multi-objective placement and sizing~\citep{martins2016placement,kim2025ppaas},
priorities affect how the reward ranks working designs.

\section{Task Specification for the Audio DAC Driver}
\label{app:tasks}
The audio DAC driver in \cref{fig:architecture} sees $16\,\Omega$
between outputs and 2\,pF from each output to ground. The smaller
static swing magnitude must be 60--100\% of the supply, with
$|I_{\texttt{in\_hi}}|\leq1\,\mu$A. At 85\% of each bit period
in a 32-bit sequence at 12.288\,Mbit/s, the differential output
must reach 25\% of the supply with the prescribed polarity.
Loaded delay must be at most 1.765\,ns. Terminal stress limits are
1.98\,V for the 1.8\,V class, 3.63\,V for \texttt{nfet\_03v3\_nvt}
and 5.5\,V for the 5\,V class.
Write the settled differential outputs at each tested point $\omega$
as $+U_\omega$ and $-V_\omega$, where $U_\omega,V_\omega>0$.
The scored static imbalance is
\[
 e_{\mathrm{bal}}=10^6\max_{\omega\in\Omega_d}
       \frac{|U_\omega-V_\omega|}{U_\omega+V_\omega}\quad\text{(ppm)}.
\]
The example reaches 74.63\,ppm. We assign weight 1 each to imbalance
and bridge resistance and 0.5 each to mean delay and area. We measure
resistance and delay without mismatch.

\section{Execution and Evaluation Details}
\label{app:compute}
\paragraph{Resources and inference costs.}
Each attempt has ten hours of offline agent time. Nine tasks allocate
four CPUs and 16\,GiB of memory, eight allocate eight CPUs and 32\,GiB,
and the power stage allocates eight CPUs and 64\,GiB. The verifier
has a separate budget. We count each distinct model response with
recorded token usage once across all session segments, including
resumed sessions. We apply the OpenRouter list prices for
11 December 2026, including cache reads, cache writes and
context-length tiers. Costs cover model calls and exclude verification.

\Cref{tab:outcomes} counts the first failure of each attempt and
the circuits each model solves in at most three attempts.

\begin{table}[ht]
\centering\small
\caption{Outcomes for 54 attempts per model. Each failure appears only
in the first applicable column. Local adds local mismatch. Full also adds gradients.}
\label{tab:outcomes}
\setlength{\tabcolsep}{2pt}
\begin{tabular*}{\linewidth}{@{\extracolsep{\fill}}lrrrrrrrrr@{}}
\toprule
 & \multicolumn{5}{c}{First failure} & \multicolumn{1}{c}{Pass}
 & \multicolumn{3}{c}{Circuits solved (of 18)}\\
\cmidrule(lr){2-6}\cmidrule(lr){7-7}\cmidrule(l){8-10}
Model & No GDS & Physical & \shortstack{w/o\\mismatch} & Local & Gradient
 & Full & \shortstack{w/o\\mismatch} & Local & Full\\
\midrule
\FailureRows
\bottomrule
\end{tabular*}
\end{table}

\subsection{Sensitivity to the Reference Layout}
\label{app:reference-sensitivity}
The task manifest records SHA-256 digests for the tests and reference
GDS. All 216 leaderboard entries match their circuit's reference digest.
We substitute each attempt's own reference in \cref{eq:ratio}, holding
candidate measurements, pass decisions and weights fixed. Of the 49
attempts with a different reference, only 15 earn performance credit
(\cref{tab:reference-sensitivity}).

\begin{table}[ht]
\centering\small
\caption{Sensitivity to reference choice on the five affected
circuits. Each row covers 12 attempts. The final two columns count
layouts that beat their assigned reference.}
\label{tab:reference-sensitivity}
\setlength{\tabcolsep}{3pt}
\begin{tabular*}{\linewidth}{@{\extracolsep{\fill}}lrrrr@{}}
\toprule
 & \multicolumn{2}{c}{Attempts differing in} & \multicolumn{2}{c}{Layouts above reference}\\
\cmidrule(lr){2-3}\cmidrule(l){4-5}
Circuit & Reference & Score & Per attempt & Per circuit\\
\midrule
\ReferenceRows
\midrule
Total & 49 & 15 & 7 & 0\\
\bottomrule
\end{tabular*}
\end{table}

Astra averages 0.741 with attempt-specific references and 0.704 with
one reference per circuit. Including the PLL win under both rules gives
eight wins and one, respectively. The model ranking is unchanged.

\clearpage
\section{Selected Upstream, Reference and Agent Layouts}
\label{app:best-layouts}
Each row shows the upstream circuit, the reference used for scoring and one
submission per model for a selected circuit from the 18-circuit evaluation.
For each model and circuit, the gallery shows the submission with the highest
unrounded reward across three attempts. Ties go to the lowest repetition
index. Dimensions below each view give width $\times$ height in $\mu$m.
Views are individually scaled. The upstream audio driver view crops the logo
outside the circuit.
\begin{center}
\includegraphics[width=.99\linewidth,height=.78\textheight,keepaspectratio]{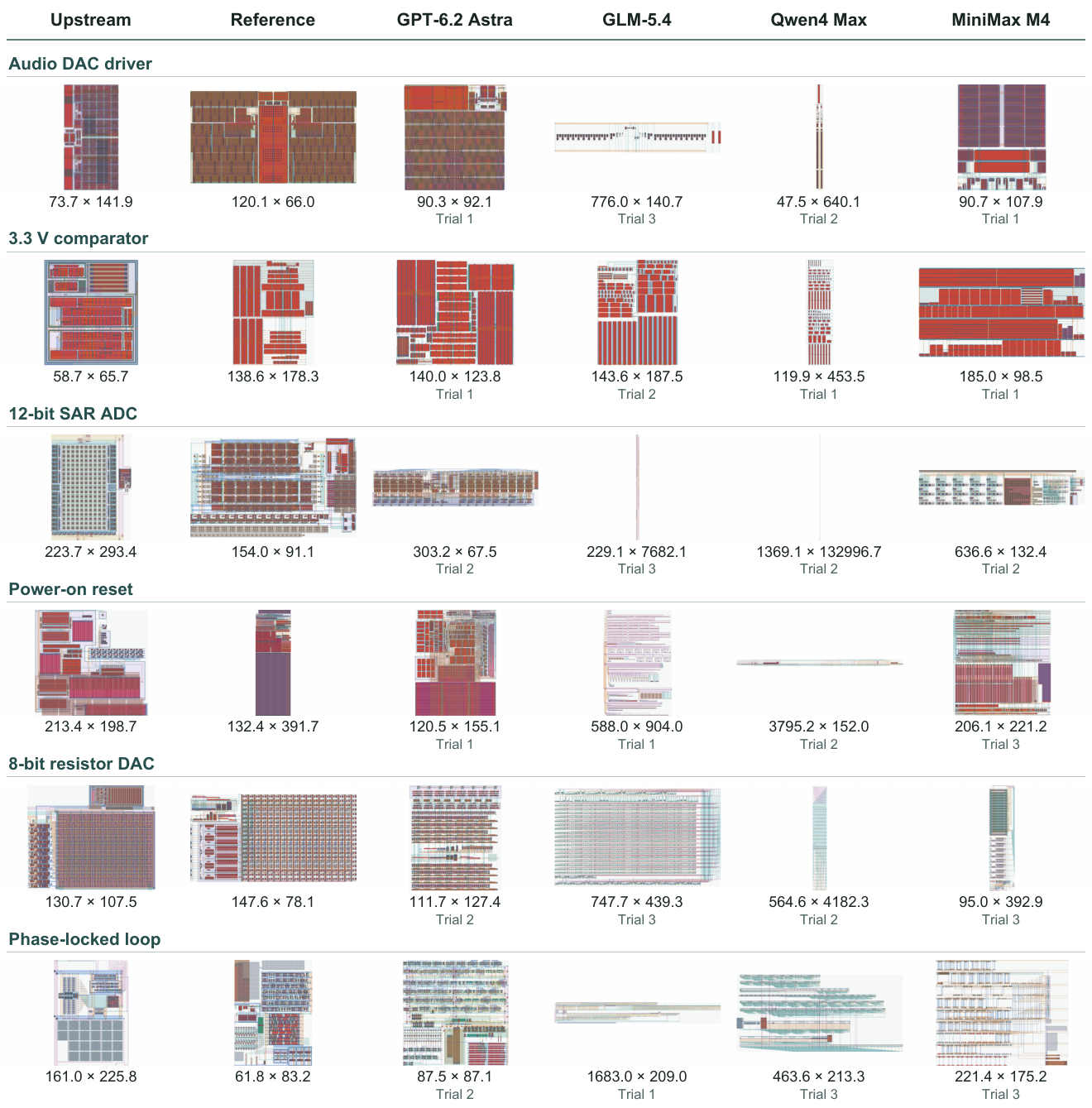}
\end{center}

\end{document}